# Fordham Intellectual Property, Media and Entertainment Law Journal

# Sweat and Subjectivity Copyright Impulses

Danny Friedmann

# Sweat and Subjectivity Copyright Impulses

## Cover Page Footnote

Associate Professor of Law, Dr., Peking University School of Transnational Law, Shenzhen, China. Contact: dannyfriedmann@stl.pku.edu.cn. I would like to thank the participants of the “XX IDP Conference on Neurotechnology and AI: Legal Frontiers and Governance,” at Universitat Oberta de Catalunya, Barcelona, July 3, 2025. I also would like to thank the participants of the “APCA 2024 Conference: The Crossvergence of Asian Copyright Standards?” at City University of Hong Kong, on Nov. 18-19, 2024. I also thank Professors Mark Feldman, Phil McConnaughay, Ray Campbell, Gilad Abiri, Andrew Kerr, Emanuel Towfigh, Rostam Neuwirth, Chen Jun, and Mathijs van Basten Batenburg for discussing parts of an earlier version of the article.

# Sweat and Subjectivity Copyright Impulses

Danny Friedmann*

*Generative artificial intelligence (gAI) is generating vast volumes of content, including visual art with minimal human effort that competes directly with visual artists and threatens to dilute human culture in the process. In response, courts and copyright offices are quietly reintroducing two doctrines long considered incompatible with modern copyright: sweat of the brow, which rewards labor over originality, and aesthetic discrimination, which risks conditioning protection on perceived merit.*

*This article is the first to demonstrate how legal authorities are reintroducing these discredited doctrines under the guise of regulating AI-assisted outputs, thereby eroding the set of copyright doctrines accepted by most jurisdictions, which this author calls copyright doctrinal acquis. This article bridges the philosophical foundations of copyright law, Lockean labor theory, Kantian autonomy, and Hegelian personality theory with questions raised by gAI and brain-computer interface convergence. It synthesizes case law from the U.S., China, and Europe to demonstrate a converging yet incoherent response to AI-generated products that threatens to resurrect rejected doctrines under new terminology.*

*This Article reframes the copyright eligibility threshold in the age of gAI not around input quantity or output quality, but around demonstrable freedom of choice and human expressive originality.*

* Associate Professor of Law, Dr., Peking University School of Transnational Law, Shenzhen, China. Contact: dannyfriedmann@stl.pku.edu.cn. I would like to thank the participants of the “XX IDP Conference on Neurotechnology and AI: Legal Frontiers and Governance,” at Universitat Oberta de Catalunya, Barcelona, July 3, 2025. I also would like to thank the participants of the “APCA 2024 Conference: The Crossvergence of Asian Copyright Standards?” at City University of Hong Kong, on Nov. 18-19, 2024. I also thank Professors Mark Feldman, Phil McConnaughay, Ray Campbell, Gilad Abiri, Andrew Kerr, Emanuel Towfigh, Rostam Neuwirth, Chen Jun, and Mathijs van Basten Batenburg for discussing parts of an earlier version of the article.

*It proposes four concrete, unprecedented policy reforms to recalibrate copyright law in light of gAI: (1) a freedom of choice requirement, (2) evidentiary support, (3) streamlined formalities, and (4) tiered registration fees.*

**To the Memory of the Artists Whose Names Have Been Lost**[1]

— Paul Landowski 1914

## INTRODUCTION

This Article argues that in the era of generative artificial intelligence (gAI), legal authorities are increasingly invoking two discredited doctrines, “sweat of the brow” and “aesthetic neutrality,” to justify their decisions to grant or deny copyright protection to AI-generated content.[2] This author urges courts and copyright offices to resist these impulses and instead rely exclusively on human expressive originality coupled with some relatively effortless formalities to tackle a possible deluge of effortless gAI generation.[3] This issue is of existential importance, since it co-determines the fate of authors, including visual artists.

---

[1] Before Paul Landowski created “Christ the Redeemer,” the statue in Rio de Janeiro, Brazil, he aspired to memorialize artists whose names had been lost. Between 1912 and 1914, Landowski created a statue that is placed in Paris’ Panthéon: two Atlas-like figures kneel, supporting an urn, surrounded by friezes of architects, dancers, sculptors, and musicians—but no painters. *See Artists Whose Names Have Been Forgotten*, PAUL LANDOWSKI, https://www.paul-landowski.com/en/portfolio/artistes-inconnus/ [https://perma.cc/SN2L-Z3J6] (last visited Sept. 26, 2025). This article aspires to spotlight the overlooked contributions of countless visual artists whose works were scraped, copied, and used without permission to train large language models that generate art that directly competes with their original expressive human art.

[2] In 1988, Professor Justin Hughes wrote that labor and rights to individual expression have much more of a siren’s call than property rights. Justin Hughes, *The Philosophy of Intellectual Property*, 77 GEO. L.J. 287, 366 (1988). Sweat of the brow and expressive neutrality, two concepts intimately connected to both labor and rights to individual expression, are luring legal authorities to use these doctrines to motivate why they grant or reject copyright protection to AI-generated content.

[3] Kadrey v. Meta Platforms, Inc., No. 23-cv-03417-VC, slip op. at 1–2 (N.D. Cal. June 25, 2025) (“Generative AI has the potential to flood the market with endless amounts of images, songs, articles, books, and more.”). Historically, effort has been considered as a proxy for human creativity. *See infra* Section I. Human creativity oftentimes requires an arduous and protracted preparation time. *See* Ulrich Kraft, *Unleashing Creativity*, 16 SCI. AM. MIND 16, 22 (2005).

In *Bartz v. Anthropic*, Judge William Alsup of the District Court of the Northern District of California compared the training of large language models (LLMs) on copyrighted works with humans reading texts.[4] In contrast, in *Kadrey v. Meta Platforms* at the same court, Judge Vince Chhabria clarified that LLM training is dramatically different from humans reading texts: “People can prompt generative AI models to produce these outputs using a tiny fraction of the time and creativity that would otherwise be required.”[5] Visual art that once required years of disciplined training[6] and the gradual refinement of artistic techniques[7] can now very rapidly be approximated or arguably displaced[8] by the submission of a series of iterative well-

---

[4] Bartz v. Anthropic PBC, No. C 24-05417 WHA, slip op. at 12 (N.D. Cal. June 23, 2025) (“Everyone reads texts, too, then writes new texts. They may need to pay for getting their hands on a text in the first instance. But to make anyone pay specifically for the use of a book each time they read it, each time they recall it from memory, each time they later draw upon it when writing new things in new ways would be unthinkable.”).

[5] *Kadrey*, slip op. at 2 (This case refers to works that were used without authorization to train an LLM, that not only might harm the market for those works, but enable the rapid generation of countless other works that compete with the originals).

[6] For example, Leonardo da Vinci continuously worked on the Mona Lisa for four years, then he refined it for another decade until his death, without ever finishing it. Nevertheless, on his deathbed he lamented that he had offended God and mankind by not having worked at his art as he should have done, according to Giorgio Vasari, his first biographer. GIORGIO VASARI, VASARI’S LIVES OF THE ARTISTS 196 (Betty Burroughs ed., Simon & Schuster 1946) (1568).

[7] For instance, during the Dutch Republic in the 17th century, an aspiring painter typically followed the guild-based apprenticeship system; from apprentice *(leerling*), via journeyman (*gezel*), to master (*meester*). It usually took 6 to 10 years from starting as an apprentice to reach the level of a master painter capable of signing works. *A Brief Overview of the Dutch Art Market in the Seventeenth Century*, ESSENTIAL VERMEER 5.0, https://www.essentialvermeer.com/dutch-painters/dutch_art/ecnmcs_dtchart.html [https://perma.cc/T8PP-9AAW] (last visited Sept. 26, 2025).

[8] *See generally* Danny Friedmann, *Creation and Generation Copyright Standards*, 14 N.Y.U. J. INTELL. PROP. & ENT. L. 51 (2024).

phrased prompts,[9] diluting the market for human-created art in the process.[10]

gAI is dramatically affecting visual art creation,[11] threatening to replace artists as well as human-created art. AI-generated products might not only harm the market for the copyrighted works that were used to train the LLM, but enable the rapid generation of countless other works that compete with the originals.[12] Before she was removed from her position,[13] Shira Perlmutter, the Register and Director of the U.S. Copyright Office, even-handedly mentioned her concern about the corrosion of the artists’ ecosystem, underlining the severity of the issue.[14] Under pressure of this technological shift with its potential dire implications to human artists, this Article revisits the standards of copyrightability to see whether it needs to be recalibrated.

---

[9] Vivian Liu & Lydia B. Chilton, *Design Guidelines for Prompt Engineering Text-to-Image Generative Models*, *in* PROCEEDINGS OF THE 2022 CHI CONFERENCE ON HUMAN FACTORS IN COMPUTING SYSTEMS 1, 1–23 (Sep. 28, 2023) (clarifying the importance of including *subject* and *style* keywords).

[10] *Kadrey*, slip op. at 1–2 (refers to copyrighted books that are used to train an LLM, that not only might harm the market for those works, but also enable the rapid generation of countless other works that compete with the originals).

[11] *See* Gareth Harris, *‘AI Will Become the New Normal’: How the Art World’s Technological Boom is Changing the Industry*, THE ART NEWSPAPER (Feb. 28, 2023), https://www.theartnewspaper.com/2023/02/28/ai-will-become-the-new-normal-how-the-art-worlds-technological-boom-is-changing-the-industry [https://perma.cc/GL3G-LSRH].

[12] *Kadrey*, slip op. at 2 (“So by training generative AI models with copyrighted works, companies are creating something that often will dramatically undermine the market for those works, and thus dramatically undermine the incentive for human beings to create things the old-fashioned way.”).

[13] The Authors Guild, *Authors Guild Condemns Purported Firing of Register of Copyrights Shira Perlmutter*, AUTHORS GUILD (May 13, 2025), https://authorsguild.org/news/ag-condemns-firing-of-register-of-copyrights/ [https://perma.cc/4KEY-FQ3P].

[14] U.S. COPYRIGHT OFF., COPYRIGHT AND ARTIFICIAL INTELLIGENCE, PART 3: GENERATIVE AI TRAINING (forthcoming 2025) (manuscript at 1) (“Others fear that unlicensed training will corrode the creative ecosystem, with artists’ entire bodies of works used against their will to produce content that competes with them in the marketplace.”). The Director also mentioned the resistance against “requiring AI companies to license copyrighted works would throttle a transformative technology, because it is not practically possible to obtain licenses for the volume and diversity of content necessary to power cutting-edge systems.” *Id.*

Nevertheless, the temptation for visual artists to use gAI is great since not engaging in it would put them at a competitive disadvantage, but it might directly impair their creativity and memory.[15] A study by MIT Media Labs research scientists, Nataliya Kosmyna et al., have shown that using an LLM as an assistant for essay writing reduced neural connections, specifically the connectivity in the alpha and theta bands of the brain,[16] which are associated with creativity and working memory.[17] For over four months, LLM users consistently underperformed at neural, linguistic, and behavioral levels compared with those who used only their brains or a search engine to do the tasks.[18]

For consumers, it is increasingly difficult to distinguish between AI-assisted images and purely human-created images. gAI is believed to have passed the artistic Turing test (meaning viewers cannot distinguish between art created by the technology and art created by humans) in 2017.[19] In 2022, the AI-generated image *Théâtre D’opéra Spatial* won the 2022 Colorado State Fair’s annual fine art competition in the category of digital art.[20] So far, the gAI is not creative in the sense that it can come up with its own truly innovative concepts.[21] It has, however, become very proficient in mimicking human creativity.[22] With AI capable of generating increasingly more refined text, images, audio and video at scale, there is the risk that in AI-assisted images the AI-generated aspects will overshadow aspects that come from human creativity.

---

[15] *See* NATALIA KOSMYNA ET AL., YOUR BRAIN ON CHATGPT: ACCUMULATION OF COGNITIVE DEBT WHEN USING AN AI ASSISTANT FOR ESSAY WRITING TASK 19 (2025).

[16] *Id.*

[17] Simone M. Ritter et al., *Eye-Closure Enhances Creative Performance on Divergent and Convergent Creativity Tasks*, 9 FRONT. PSYCHOL. 1, 2315 (2018) (EEG studies link alpha brainwaves to creativity, interpreting them as heightened focus on internal representations and reduced attention to external stimuli).

[18] KOSMYNA ET AL., *supra* note 15.

[19] *See* Graham Oppy & David Dowe, *The Turing Test*, STAN. ENCYC. PHIL. (rev. Oct. 4, 2021), https://plato.stanford.edu/entries/turing-test/ [https://perma.cc/VJD8-NLBM] (“The phrase ‘The Turing Test’ is most properly used to refer to a proposal made by Turing (1950) as a way of dealing with the question whether machines can think.”); Sarah Cascone, *AI-Generated Art Now Looks More Convincingly Human Than Work at Art Basel, Study Says*, ARTNET NEWS (July 11, 2017), https://news.artnet.com/art-world/rutgers-artificial-intelligence-art-1019066 (on file with the Fordham Intellectual Property, Media & Entertainment Law Journal) (noting that, in 2017, there was already media attention to AI-generated art that was alleged to have met the artistic Turing test); Micaela Mantegna, *ARTificial: Why Copyright Is Not the Right Policy Tool to Deal with Generative AI* (Apr. 22, 2024) 133 YALE L.J.F. 1126, 1148 (coining the term “Artistic Turing Test”).

[20] Jason Allen used at least 624 prompts, but his initial nondisclosure of the AI-generated content was a material factor for the U.S. Copyright Office to a heightened review and eventual denial of full copyright protection. Letter from Suzanne V. Wilson, General Counsel and Associate Register of Copyrights, U.S. Copyright Off. Rev. Bd. to Tamara

Although it is difficult to distinguish between creation and generation, it is not impossible if the AI-service providers and the copyright office were to share information about the generated content and metadata, respectively, as this author has explained in previous works.[23]

The art market will not be immune from the law of price and demand, which will inevitably cause a drop in art prices once these AI-generated products have saturated the market,[24] undermining the competitiveness of human artists. AI-generated images not only lack what Walter Benjamin called the “aura,” the unity of time and place,[25] but also result from a semantic decapitation of often copyrighted works.[26] This learning process takes place during

---

Pester, Tamara S. Pester, LLC (Sept. 5, 2023) (on file with the Fordham Intellectual Property, Media & Entertainment Law Journal) (affirming denial of registration) [hereinafter Théâtre D’opéra Spatial Letter].

[21] Kayle Chayka, *A.I. Is Homogenizing Our Thoughts*, NEW YORKER, (June 25, 2025), https://www.newyorker.com/culture/infinite-scroll/ai-is-homogenizing-our-thoughts [https://perma.cc/VY97-4N5N] (“A.I. is a technology of averages: large language models are trained to spot patterns across vast tracts of data; the answers they produce tend toward consensus, both in the quality of the writing, which is often riddled with clichés and banalities, and in the calibre of the ideas.”).

[22] Martin Senftleben, *Generative AI and Author Remuneration*, 54 INT’L REV. INTELL. PROP. & COMPETITION L. 1535, 1536, 1538 (2023) (“Machines are capable of mimicking human literary and artistic works only after having had the opportunity to derive the patterns for its own literary and artistic production from myriad human creations that served as resources for training purposes.”).

[23] Friedmann, *supra* note 8, at 118; *see also* Danny Friedmann, *Copyright Office as Pivot Between Copyright Holders and AI-Service Providers*, KLUWER COPYRIGHT BLOG (May 15, 2025), https://copyrightblog.kluweriplaw.com/2024/05/15/copyright-office-as-pivot-between-copyright-holders-and-ai-service-providers/ [https://perma.cc/J98L-5CRA].

[24] Harris, *supra* note 11.

[25] WALTER BENJAMIN, *The Work of Art in the Age of Mechanical Reproduction*, in ILLUMINATIONS 1, 4 (Hannah Arendt ed., Harry Zohn trans., Schocken Books 1969) (1935).

[26] The Swiss AI Initiative demonstrated that it is possible to train an LLM exclusively on works that are licensed or in the public domain. Florian Meyer & Mélissa Anchisi, *A Language Model Built for the Public Good*, ETH ZÜRICH (July 9, 2025),

unsupervised LLM training, which Professor Matthew Sag calls “non-expressive use of expressive works.”[27] But the non-expressive use of expressive works transforms the LLM into an expressive machine, inviting everyone to generate massive amounts of products that mimic human expression.[28] Individuals with an internet connection but without conventional artistic training, skills or predisposition, can relatively effortlessly have access to gAI that can produce paintings, literature, music, and film.[29] gAI text-to-image models, such as DALL-E, Midjourney, Stable Diffusion, have accelerated the democratization of “artistic” output,[30] and are diluting human culture.[31] This Article demonstrates that legal authorities have succumbed to the lure of the “sweat of the brow,” and aesthetic discrimination, in order to control the flood of copyright requests of these relatively effortless AI-generated images. However, these two doctrines are incompatible with the foundational copyright criteria: to be copyrightable, the work must be an original work of authorship fixed in a tangible medium of expression.[32] These criteria are shared

---

https://ethz.ch/en/news-and-events/eth-news/news/2025/07/a-language-model-built-for-the-public-good.html [https://perma.cc/T22C-B3N2].

[27] *See* Matthew Sag, *Copyright Safety for Generative AI*, 61 HOUS. L. REV. 295, 295, 343 (2023). (“While generative AI is trained on millions and sometimes billions of copyrighted works, it is not inherently predicated on massive copyright infringement.”).

[28] See Kadrey v. Meta Platforms, Inc., No. 23-cv-03417-VC, slip op. at 28 (N.D. Cal. June 25, 2025).

[29] One could argue that the user of gAI still needs to learn some prompt engineering skills. Bozkurt & Sharma define prompt engineering as “the process of designing, crafting, and refining inputs to elicit specific responses from a generative AI model, aiming to optimize interaction outcomes through careful consideration of the prompts.” Aras Bozkurt & R.C. Sharma, *Generative AI and Prompt Engineering: The Art of Whispering to Let the Genie Out of the Algorithmic World*, 18 ASIAN J. DISTANCE EDUC. i, ii (2023).

[30] According to a Renaissance source, in Ancient Greece, it was forbidden for slaves to learn painting, reserving this “art of painting” for free citizens of “noble intellects”. *See* LEON BATTISTA ALBERTI, *On Painting*, *in* ART HUMANITIES PRIMARY SOURCE READER 28 (Cecil Grayson trans., Penguin Books 1991) (1436); *see also* Maja Bak Herrie et al., *Democratization and Generative AI Image Creation: Aesthetics, Citizenship, and Practices*, 40 AI & SOC’Y 3495, 3500 (2025).

[31] Danny Friedmann, *Copyright as Affirmative Action for Human Authors Until the Singularity*, 73 GRUR INT’L 1–2 (2023); Friedmann, *supra* note 8, at 72; Molly Crabapple et al., *An Open Letter to the Art Community on AI Image Generation*, ARTISTIC INQUIRY (Jan. 15, 2023), https://artisticinquiry.org/AI-Open-Letter [https://perma.cc/59GN-CYPA] (“Generative AI art is vampirical, feasting on past generations of artwork even as it sucks the lifeblood from living artists. Over time, this will impoverish our visual culture.”).

[32] 17 U.S.C. § 102(a).

by most jurisdictions, part of the foundation of copyright law this author refers to as the copyright doctrinal *acquis*.[33] gAI systems were initially reliant on precise human input, first in the form of code,[34] then through detailed prompts and parameters,[35] and they are evolving toward adaptive autonomy.[36] These models increasingly internalize user preferences through iterative feedback, learning to replicate personal styles and aesthetic sensibilities with minimal instruction.[37] As a result, the paradigm shifts from human artistic creation to AI-driven generation, in which the human creator’s role is recast as conceptual initiator, curator,[38] or editor while the labor of execution is delegated to the gAI. Before the gAI era, some contemporaneous conceptual artists already exhibited this process. Jeff

---

[33] *See infra* Parts II–III.

[34] *See, e.g.*, Mark K. Anderson, *‘Aaron’: Art from the Machine*, WIRED (May 12, 2001), https://www.wired.com/2001/05/aaron-art-from-the-machine/ [https://perma.cc/Y3F4-NE36] (describing how Harold Cohen, artist and University of California at San Diego art professor, has been working on the art-creating program, “Aaron,” since 1973, using one of the oldest programming language LISP).

[35] ALEC RADFORD EL AL., IMPROVING LANGUAGE UNDERSTANDING BY GENERATIVE PRE-TRAINING 1 (OpenAI 2018) (“In contrast to previous approaches, we make use of task-aware input transformations during fine-tuning to achieve effective transfer while requiring minimal changes to the model architecture,” showing that the authors do not redesign the neural network for every new task, but adjust the way the input is formatted during fine-tuning in a way that reflects the specific task at hand).

[36] ALLYSON I. HAUPTMAN ET AL., ADAPTIVE AUTONOMY AS A MEANS FOR IMPLEMENTING SHARED ETHICS IN HUMAN-AI TEAMS, (Carnegie Mellon Univ. Software Eng’g Inst. 2022) (defining adaptive autonomy as a process by which the agent changes at what level of autonomy it is operating).

[37] *See* XULU ZHANG ET AL., GENERATIVE ACTIVE LEARNING FOR IMAGE SYNTHESIS PERSONALIZATION 2 (2024) (noting that DreamBooth one needs 3 to 5 images before the model is fine-tuned); s*ee also* DIMITRI VON RÜTTE ET AL., FABRIC: PERSONALIZING DIFFUSION MODELS WITH INTERACTIVE FEEDBACK 1-2 (2023) (describing a training-free approach that uses iterative human feedback images to guide diffusion model sampling—effectively internalizing user aesthetic preferences without fine-tuning through gradient updates).

[38] *See* Edward Lee, *Prompting Progress: Authorship in the Age of AI*, 76 FLA. L. REV. 1445, 1445 (2024); *see also* BOTTO, http://botto.com (on file with the Fordham Intellectual Property, Media & Entertainment Law Journal) (last visited Oct. 6, 2025) (describing “Botto” as a decentralized autonomous artist that generates art in perpetuity, governed by a community of over 1,500 human stewards (BottoDAO), that guides Botto’s proposals and indirectly steer the artistic development of Botto, impacting theme, style, and imagery of each creation); *see also* Mark A. Lemley, *How Generative AI Turns Copyright Law Upside Down*, 25 SCI. & TECH. L. REV. 21, 21 (2024) (“[C]reativity will be lodged in asking the right questions, not in creating the answers.”).

Koons is a good example; he has an extensive artistic team on payroll that executes his concepts.[39] He can therefore assert copyright in those projects under the work-made-for-hire doctrine.[40]

This article takes the normative position that both the reintroduction of labor-based protection and the erosion of aesthetic and ethical neutrality are unwarranted and destabilizing the copyright doctrinal *acquis*. Copyright’s function is not to reward effort nor merit but to incentivize and preserve human original expression. The eligibility of copyright protection for AI-generated images should hinge on demonstrable freedom of choice, while the registration process should involve relatively effortless formalities. This approach balances efficiency with safeguards against potential harms, such as a deluge of registrations overwhelming the copyright office, the displacement of human creators in the market,[41] and the rise of copyright trolls who exploit mass litigation or DMCA takedowns[42] to suppress downstream creativity, ultimately threatening the Public Commons.[43]

As human skills atrophy and gAI becomes more powerful, this technology will converge with brain-computer interface (BCI). Extrapolating these trends will improve the recording and translation of brainwaves by BCI, which will then be generated via AI into images or video of ever higher resolution. In other words, with one’s thoughts one can relatively effortlessly create images or videos that are generated by AI to visualize them. Similar to AI-generated products, this requires hardly any effort.

---

[39] *Jeff Koons*, THE ART STORY, https://www.theartstory.org/artist/koons-jeff/ [https://perma.cc/N9GE-YWZU] (last visited Sept. 21, 2025) (“Although carefully designed by Koons, his work is created in his studio by a large staff force that build, paint, or fabricate his pieces, often producing multiple copies of the same artwork.”).

[40] 17 U.S.C. § 101, 201(b); Annemarie Bridy, *The Evolution of Authorship: Work Made by Code*, 39 COLUM. J.L. & ARTS 395, 400 (2016) (pointing to the work-made-for-hire doctrine to substantiate the position that the anthropocentric view on authorship is not justified).

[41] Kadrey v. Meta Platforms, Inc., No. 23-cv-03417-VC, slip op. at 3 (N.D. Cal. June 25, 2025).

[42] *See* Pamela Samuelson, *Is Copyright Reform Possible?*, 126 HARV. L. REV. 740, 759 (2013) (defining copyright trolls as “rightsholders who threaten or bring infringement lawsuits in order to induce users to pay to settle weak claims”); Shyamkrishna Balganesh, *The Uneasy Case Against Copyright Trolls*, 86 S. CAL. L. REV. 723, 732 (2013) (explaining that a copyright troll refers to an entity whose business revolves around the systematic legal enforcement of copyrights in which it has acquired a limited ownership interest); Lee, *supra* note 38 (applying copyright trolls to gAI that create copyright thickets).

[43] Mantegna, *supra* note 19, at 1129 (arguing that extending copyright to AI-generated outputs would shrink the public domain, lock up expressive works for 70–100 years and create an “ouroboros copyright poisoning” that would stifle innovation).

Users of gAI or BCI systems do not need copyright protection as an incentive,[44] since it is relatively effortless, fast, and with marginal costs approaching zero. Nevertheless, the U.S. Copyright Office and the Beijing Internet Court[45] have decided that if there is sufficient human intervention in an AI-assisted product it can be protected under copyright law.[46] This article proposes four concrete, unprecedented policy reforms to recalibrate copyright law in light of gAI: (1) requirement of freedom of choice, and (2) evidentiary support; (3) implementing streamlined formalities, and (4) tiered registration fees.

The remainder of this article unfolds in the following parts; Part I examines the Lockean labor theory,[47] and the utilitarian theory as justifications for the existence of copyright as a publicly conferred private monopoly.[48] In particular, the sweat of the brow doctrine will be assessed as a standard for copyright eligibility. It recounts how nineteenth-century courts in the U.K., and U.S. initially embraced industrious collection as base for copyright protection, and how this approach was gradually abandoned in favor of an originality requirement for creative expression.

---

[44] Daniel Gervais, *The Machine as Author*, 105 IOWA L. REV. 2053, 2062–63 (2020) (“[M]achines do not create in response to incentives, granting copyright to AI outputs fails the incentive justification underlying copyright law”); Lemley, supra note 38, at 37, 40 (arguing that generative AI challenges traditional incentives, and might reverse the usual logic of copyright by reducing the need for incentives to create while increasing the need for access).

[45] Li Yunkai v. Liu Yuanchun, A Dispute Over Copyright Infringement of the Right of Authorship and Right of Communication Through Information Network (李昀锴诉刘元春侵害作品署名权、信息网络传播权纠纷案), Jing 0491 Min Chu 11279 Hao (Beijing Internet Ct. Nov. 27, 2023), *translated in* GEO. WASH. UNIV. CTR. FOR L. & TECH. (Jiaying Zhang & Yuqian Wang trans.) [hereinafter Li v. Liu].

[46] On 30 January 2025, the US Copyright Office registered “A Single Piece of American Cheese.” *Detailed Record View: Registration Record VAu001543942*, U.S. COPYRIGHT OFF., https://publicrecords.copyright.gov/detailed-record/37990563 [https://perma.cc/GLX5-WEHX] (last visited Oct. 19, 2025). The U.S. Copyright Office ultimately agreed and registered the work on the basis of the “selection, coordination, and arrangement of material generated by artificial intelligence”; *see also How We Received the First Copyright for a Single Image Created Entirely with AI-Generated Material*, INVOKE, https://44037860.fs1.hubspotusercontent-na1.net/hubfs/44037860/Invoke-First-Copyright-Image-AI-Generated-Material-Report.pdf [https://perma.cc/6E62-F7CV].

[47] JOHN LOCKE, TWO TREATISES OF GOVERNMENT 95–106 (Peter Laslett ed., Cambridge Univ. Press 1988) (1690).

[48] PETER DRAHOS, A PHILOSOPHY OF INTELLECTUAL PROPERTY 241 (ANU Press 1996) (calling it “the privates [sic] uses of a publicly granted monopoly privilege”).

The aesthetic preferences and ethical predilections of an author are strongly connected with the work of the author. In 1903, in *Bleistein*,[49] Justice Oliver Wendell Holmes Jr. of the Supreme Court warned against aesthetic discrimination. And in 1979, in *Mitchell*,[50] Judge John Cooper Godbold of the Fifth Circuit warned against moral discrimination.

Part II explores the relationship between the personality theory as a justification for copyright, understood as a government-sanctioned right, and the role expressive (aesthetic and ethical) neutrality plays in regard to copyright eligibility.

Part III reconsiders Locke’s labor theory and its utilitarian adaptation in the Copyright Clause of the U.S. Constitution, specifically to assess whether these frameworks can justify granting copyright to AI-generated content. This Part demonstrates how the advent of AI-generated content has caused a de facto revival of labor-centric decisions by courts and the copyright offices. It analyzes, in particular, the case law from the U.S. Copyright Office and the Beijing Internet Court to demonstrate how legal authorities are increasingly tying authorship to human input, highlighting human effort, skill, and oversight in gAI outputs. Although the algorithms of gAI can include certain incentives to create, the human exceptionalist view[51] would be that these inducements are artificial. Therefore, in light of the Copyright Clause and its role in incentivizing human creativity, it is understandable that legal authorities want to ensure sufficient human intervention.[52] But such reasoning risks defying *Feist*’s legacy,[53] by allowing effort to substitute for creativity.

---

[49] *See* Bleistein v. Donaldson Lithographing Co., 188 U.S. 239, 251 (1903).

[50] Mitchell Brothers Film Group v. Cinema Adult Theater, 604 F.2d 852, 854 (5th Cir. 1979), cert. denied, 445 U.S. 917 (1980).

[51] Naruto v. Slater, 888 F.3d 418, 426 (9th Cir. 2018). Urantia Found. v. Maaherra, 114 F.3d 955, 957–59 (9th Cir. 1997) (holding that a book containing words “‘authored’ by non-human spiritual beings” can only gain copyright protection if there is “human selection and arrangement of the revelations”).

Part IV confronts the growing threat of aesthetic discrimination in modern jurisprudence, particularly under the Visual Artists Rights Act and in relation to the emergence of gAI, especially since 2018. It highlights subtle shifts in tone and doctrine, a qualitative creep, evident in contemporary rulings and legislation that introduce terms like “recognized stature,” and “intellectual achievement.” Through examples in both non-AI and AI settings, this Part reveals how courts may be sliding toward evaluating the quality or degree of creativity, thereby eroding the neutrality principle. In addition, ethical discrimination will be reviewed. This Part also examines the personality theory as a potential standard for assessing AI-generated content under copyright law.

Part V extrapolates existing trends in BCI and gAI. The convergence of these two trends will also lead to the temptation to apply the sweat of the brow doctrine. gAI-tools will become ever more powerful, democratizing effortless creativity for people without traditional creative skills, while the humans’ skills become less, and their input more passive. Nevertheless, the BCI-gAI convergence might herald a renaissance in human creativity.

---

[52] The U.S. Copyright Office’s guidance makes clear that AI-assisted works could be protected under copyright if there is sufficient human authorship. *See Copyright Registration Guidance: Works Containing Material Generated by Artificial Intelligence*, 88 Fed. Reg. 16,190 (Mar. 16, 2023) (to be codified at 37 C.F.R. pt. 202). The U.S. Copyright Office refused to register the image that was alleged to be autonomously generated by an AI because of a lack of human intervention, which was affirmed by the District Court for the District of Columbia. *See* Letter from Shira Perlmutter, Register of Copyrights, U.S. Copyright Off. Rev. Bd. to Ryan Abbott, Brown, Neri, Smith & Khan, LLP (Feb. 14, 2022) (on file with the Fordham Intellectual Property, Media & Entertainment Law Journal); *see also Thaler v. Perlmutter*, 687 F. Supp. 3d 140, 146 (D.D.C. 2023); Ryan E. Gooding, *Recognizing Partial AI Authorship: Toward a More Permissive Copyright Regime*, WIS. L. REV. 1333, 1360 (2024) (criticizing the U.S. Copyright Office’s guidance for excluding AI-generated content and notes that the Constitution and the Copyright Act do not expressly mandate human authorship and that the current rule conflates derivative and compilation doctrines). *But see* Robert C. Denicola, *Ex Machina: Copyright Protection for Computer-Generated Works*, 69 RUTGERS U. L. REV. 251, 261–63 (2016) (calling the distinction between creation and generation unnecessary, and contends that works produced by algorithms are “indistinguishable in substance and value” from human works.).

[53] Feist Publ’ns, Inc. v. Rural Tel. Serv. Co., 499 U.S. 340, 345 (1991).

Finally, the Conclusion provides four concrete proposals to control the flood of relatively effortless generated products: first, requiring a copyright registrant demonstrable freedom of choice in the creative process; second, imposing evidentiary standards for proving human input; third, maintaining low burden formalities for human authored claims; fourth, raising registration fees for gAI assisted works to deter mass low effort filings. These recommendations are based on human original expressiveness and zero tolerance for effort-based and judicial taste-testing.

# I. The Rise and Fall of Sweat of The Brow

## *A. Labor Theory Justification of Copyright*

Since we are born free,[54] and freedom can be defined as the absence of restraints,[55] any restraint on this natural freedom must come with good justifications. One such justification is John Stewart Mill’s harm principle.[56] To use someone’s work without permission would deprive an author the possibility to be remunerated for his intellectual labor.[57] Thus, copyright could be a just justification to prevent this. Locke’s axiom of his labor theory is that every person owns their own body. The fruits of the labor of the person’s body are also owned by that person.[58] Locke argued that if one takes something out of the state of nature and mixes it with one’s labor by combining them, that resulting product is the property of that creator.[59] Locke’s labor theory can be used in case of intellectual labor as a natural law justification for intellectual property.[60] Thus, if one mixes paint, paper, and brush with one’s intellectual labor, the creation, a painting, is one’s intellectual property.

---

[54] Jean-Jacques Rousseau, The Social Contract & Discourses 12 (G.D.H. Cole trans., Ernest Rhys ed., J.M. Dent & Sons 2014) (1762) (“How can man, who is born free, rightly come to be everywhere in chains?”).

[55] Isaiah Berlin, Two Concepts of Liberty 1 (Oxford University Press 1959) (describing how the negative sense of liberty poses the question, “What is the area within which the subject — a person or group of persons — is or should be left to do or be what he is able to do or be, without interference by other persons?”).

[56] In 1859, John Stewart Mill wrote: “The only freedom which deserves the name is that of pursuing our own good in our own way, so long as we do not attempt to deprive others of theirs or impede their efforts to obtain it.” Vicki Hsueh & Shirin Deylami, *1:11: John Stewart Mill — Excerpts from On Liberty, 1859*, LibreTexts Social Scis., https://socialsci.libretexts.org/Courses/Western_Washington_University/Introduction_to_Political_Theory_I/01%3A_Readings/1.11%3A_John_Stuart_Mill__Excerpts_from_On_Liberty_1859 [https://perma.cc/KJ34-USCF] (last visited Oct. 9, 2025). This author holds that “non-harm” principle would be a better name.

[57] *See* Martin Senftleben, *Remuneration for AI Training - A New Source of Income for Journalists?*, *in* Cambridge Handbook of Media L. and Pol’y in Eur. (forthcoming); Senftleben, *supra* note 22, at 1544. *But see* Gene Maddaus, *Trump Rejects Idea of Paying Copyright Holders for AI Training: ‘It Just Doesn’t Work That Way’*, Variety (Jul. 23,

Professor Wendy Gordon argued that Locke influenced the framers of the U.S. Constitution.[61] In Federalist No. 43, James Madison refers generally to the power granted by Article I, Section 8, Clause 8 of the Constitution, “A power ‘to promote the progress of science and useful arts, by securing, for [~~a~~] limited time, to authors

---

2025), https://variety.com/2025/politics/news/trump-rejects-ai-training-compensation-1236468459/ [https://perma.cc/DJ8A-7A4L] (detailing how, in a speech at an AI summit in Washington, D.C., President Donald Trump argued that remunerating copyright holders for training LLMs is undesirable with a view to the geopolitical competition with China on AI hegemony, and he asserted that it is unrealistic since it is contractually too complex).

[58] LOCKE, *supra* note 47, at 305–306 (“Though the Earth, and all inferior Creatures be common to all Men, yet every Man has a Property in his own Person. This no Body has any Right to but himself. The Labour of his Body, and the Work of his Hands, we may say, are properly his. Whatsoever then he removes out of the State that Nature hath provided, and left it in, he hath mixed his Labour with, and joyned to it something that is his own, and thereby makes it his Property.”).

[59] *See* LOCKE, *supra* note 47, at 306–307.

[60] *See* Wendy J. Gordon, *A Property Right in Self-Expression: Equality and Individualism in the Natural Law of Intellectual Property*, 102 YALE L.J. 1533, 1540 (1993) (explaining how Locke’s theory held that individuals have a natural right to own the fruits of their labor).

[61] *Id.*; *see* Matthew Miyamoto, Political Legacy: John Locke and the American Government 27 (Jan. 2016) (B.S. honors thesis, University of Oregon) (on file with the Fordham Intellectual Property, Media & Entertainment Law Journal) (detailing how the Federalist Papers refer to many of Locke’s ideas); THE FEDERALIST NO. 85 (Alexander Hamilton) (detailing how Alexander Hamilton wrote that the United States was founded on “the voluntary consent of a whole people”); Teresa M. Blake, *Were the Framers - and the Writers Who Influenced Them - Unable to Foresee the Extent of Secularization That Could Result from the Separation of Church and State?*, 33 CAMPBELL L. REV. 723, 725 (2011) (seeing that great thinkers drew on earlier thought, this Comment turns from Madison and Jefferson to Locke and Smith as the Framers’ foundation); *see also* Gregory S. Alexander, *Time and Property in the American Republican Legal Culture*, 66 N.Y.U. L. REV. 273, 274n.1, 282–283, 331 n.243 (1991) (discussing Locke’s indirect but pervasive influence on The Federalist).

and inventors, the exclusive right to their respective writings and discoveries.’[62] The utility of this power will scarcely be questioned.”[63]

### 1. Two Provisos

Locke’s theory of labor-based acquisitions is restrained by two provisos.[64]

#### a) “Enough, And As Good”

The first, “enough, and as good,” applied to the state of nature, a vast land without enclosure or property claims, where one may mix labor with natural resources, such as harvesting blueberries, only if enough remains for the Commons and the land is left equally good. It addresses how to balance a laborer’s right to exclude with the Commons’ right to continued use.[65] If there is “enough, and as good left” in common for others after the appropriation, then it is as if nothing was appropriated.[66]

When applying this proviso to copyright law, it supplies that authors should not exclude third persons from copying their work if that would stifle potential follow-on creativity.[67] Put differently, the acquisition of an intellectual object is permissible so long as it does not diminish anyone else’s well-being relative to their condition immediately prior to the acquisition.[68] One can argue that the proviso was implicitly applied in *Feist.* By denying “sweat of the brow” protection for telephone listings, the Court ensured that raw facts remain free for everyone.[69] That leaves subsequent creators with resources ‘as good’ as those appropriated by the first compiler. Another example where “enough, and as good” could have been preserved was *Baker v. Selden*.[70] Here, the Supreme Court distinguished between unprotected ideas or systems and protected expressions.[71] To protect ideas would prevent others from expressing that idea in their original way, and would take too much from the Commons.[72] The merger theory is another illustration. It denies copyright protection to an expression when the idea and the expression cannot be separated, and effectively gives the author exclusive rights over the idea itself. In such cases, copyright must yield to the public domain, because protecting the only, or one of very few ways, of expressing an idea would violate the idea/expression dichotomy and threaten to remove functional or conceptual content from the Commons.[73] However, one can argue that if instructions are made increasingly fine-grained, these ideas will eventually turn into expressions of an idea.[74]

---

[62] In contrast to The Federalist No. 43, the Constitutional Clause has several words in uppercase and deals with “Times” instead of “a time”: “A power ‘To promote the Progress of Science and useful Arts, by securing, for limited Times to Authors and Inventors the exclusive Right to their respective Writings and Discoveries.” *Compare* U.S. CONST. art. I, § 8, cl. 8 *with* THE FEDERALIST NO. 43 (James Madison).

[63] THE FEDERALIST NO. 43 (James Madison).

[64] *See* LOCKE, *supra* note 47, at 116 (“For this *Labour* being the unquestionable Property of the Labourer, no man but he can have a right to what that is once joyned to, at least where there is enough, and as good left in common for others.”).

[65] LOCKE, *supra* note 47, at 304 (discussing the idea of property held in common, stating “God gave the World to *Adam* and his Posterity in common”).

[66] Gordon, *supra* note 60, at 1563.

[67] Gordon, *supra* note 60, at 1563–64.

[68] Adam D. Moore, *A Lockean Theory of Intellectual Property Revisited*, 49 SAN DIEGO L. REV. 1069, 1076 (2012).

### b) “Non-Spoilage”

Locke’s non-spoilage proviso holds that individuals may appropriate from the commons only what they can use before it spoils, thereby preventing waste and ensuring the continued availability of resources for others.[75] In the state of nature, this meant that perishable goods could be taken only in quantities that could be consumed before decay; surplus appropriation without use violated natural law because it deprived others without producing benefit. This principle reflects Locke’s view that property rights are not absolute but circumscribed by duties to avoid harm to the commons and to preserve resources for future use. Locke’s second proviso, the non-spoilage requirement, is arguably a mirror version of the first proviso, since “enough and as good,” is a form of non-wastful use. Where the first proviso prevents hoarding and destructive over-appropriation, the second proviso is the result of this restraint: no monopolization and sufficient opportunities such that none go to waste.

---

[69] *See* Feist Publ’ns, Inc. v. Rural Tel. Serv. Co., 499 U.S. 340, 349 (1991).

[70] *See* Baker v. Selden, 101 U.S. 99, 103–04 (1879) (“The very object of publishing a book on science or the useful arts is to communicate to the world the useful knowledge which it contains . . . The use of the art is a totally different thing from a publication of the book explaining it.”).

[71] *See id.* at 104 (“Those who appropriate ideas with a view to doing nothing with them arguably infringe Locke’s spoilage proviso.”).

[72] Expression of ideas falls under the First Amendment. U.S. CONST. amend. I.

[73] *See* Pamela Samuelson, *Reconceptualizing Copyright’s Merger Doctrine*, 63 J. COPYRIGHT SOC’Y U.S.A. 417, 463 (2016).

[74] Friedmann, *supra* note 8, at 115.

[75] *See* LOCKE, *supra* note 47, at 118, 120 (“Nothing was made by God for Man to spoil or destroy . . . If the fruits rotted, or the venison putrefied before he could spend it, he offended against the common law of nature, and was liable to be punished.”).

## *B. Utilitarian Theory Justification of Copyright*

The liberal premise influenced by utilitarianism is that in principle there should not be any law, unless the law can be justified by raising the general welfare of the public. One can argue that if everyone could copy expressions of the ideas of any author, there often would not be much incentive for authors to invest time and effort in their specific expression of the idea. Thus, fewer authors would create expressive works, detracting from society. This justifies copyright protection for expressive works. Jeremy Bentham might have regarded both Locke’s labor-based property rights and personality-based moral rights as dubious insofar as each rests on natural-rights foundations principles he famously condemned as “simple nonsense . . . rhetorical nonsense—nonsense upon stilts.”[76] Bentham held that rights are not natural or inalienable, but rather legal constructs justified only if they serve the general welfare, that is, if they promote the greatest happiness of the greatest number.[77]

In common-law jurisdictions such as the U.S., utilitarianism has long provided the dominant justification for copyright,[78] emphasizing a balance between public access and incentives for creation. Rooted in the premise that limiting exclusive rights spurs production, this approach grants authors a temporary monopoly over reproduction, derivative works, distribution, and public display[79] until the work enters the public domain. The Statute of Anne of 1710[80] established this incentive-based model, directly influencing the framers of the Constitution in 1787. At the Constitutional Convention, James Madison and Charles Pinckney proposed language both to secure authors’ rights for limited terms and to advance knowledge, culminating in the Copyright Clause’s synthesis of Lockean labor rewards with Enlightenment ideals of public benefit.[81] The Copyright Act of 1790 adopted the Statute of Anne’s structure, later extending it far beyond its original scope. This author has argued that terms of life plus seventy years depart from meritocratic principles, rewarding heirs with no creative contribution.[82] Reflecting its utilitarian foundation, Congress explicitly confirmed in 1909 that copyright rests not on natural rights, but on promoting public welfare through limited-term exclusivity.[83]

---

[76] 2 JEREMY BENTHAM, *Anarchical Fallacies*, *in* 2 THE WORKS OF JEREMY BENTHAM 914 (John Bowring ed., 1843).

[77] *See* JEREMY BENTHAM, A FRAGMENT ON GOVERNMENT 62 (Jonathan Bennett ed., 2020) (1776), *reprinted in* EARLY MODERN TEXTS.

[78] ROBERT P. MERGES, JUSTIFYING INTELLECTUAL PROPERTY 94 (2011) (“[T]he United States is the home of a utilitarian brand of IP law; in Europe a rights-based, natural law vision predominates.”).

The incentive premise holds that individuals are unlikely to engage in expressive labor absent the prospect of reward.[84] Creativity-based copyright laws should fix this market failure.[85] As Samuel Johnson quipped, “No man but a blockhead ever wrote, except for money,” as recorded by James Boswell.[86] The reality is more nuanced. The utilitarian theory, grounded in the Copyright Clause, treats copyright not as a natural or moral entitlement but as a legislative instrument to “promote the Progress of Science and useful Arts”[87] by granting limited exclusive rights. Under this view, copyright is a means of fostering the creation and dissemination of works for public benefit.[88] Professor Jessica Litman likens this to filling a vast warehouse with copyrighted works,[89] prioritizing volume over artistic merit,[90] on the assumption that without such incentives, cultural production would decline and the public would face creative scarcity.

---

[79] 17 U.S.C. § 106.

[80] Statute of Anne, 1710, 8 Ann., c. 19 (Gr. Brit.).

[81] Oren Bracha, *Commentary on the Intellectual Property Constitutional Clause 1789*, *in* PRIMARY SOURCES ON COPYRIGHT (1450–1900) (Lionel Bently & Martin Kretschmer eds., 2008).

[82] Danny Friedmann, *Meritocracy of Intellectual Property Within the Bandwidth of Equality: Calibrating the Engine of Creativity, Commerce and Innovation*, 38 INT’L J. SEMIOTICS L. 1433, 1435 (2025); *see also* Deven R. Desai, *The Life and Death of Copyright*, 2011 WIS. L. REV. 219, 259 (2011) (holding that copyright protection after the author’s death is unjustified.).

[83] H.R. Rep. No. 2222, at 7 (1909); *see* H. COMM. ON THE JUDICIARY, 87TH CONG., REPORT OF THE REGISTER OF COPYRIGHTS ON THE GENERAL REVISION OF U.S. COPYRIGHT LAW 5 (U.S. Gov’t Printing Off. 1961).

[84] Hughes refers, in the case of “idea-makers,” to the possibility that their intellectual labor is unpleasant in relative rather than absolute terms. Hughes, *supra* note 2, at 304.

[85] *But see* Dennis S. Karjala, *Copyright and Creativity*, 15 UCLA ENT. L. REV. 169 (2008) (tying protection to creativity risks under-producing low-creativity works and raises the question whether copyright scope should track the required creativity).

[86] JAMES BOSWELL, LIFE OF JOHNSON 302 (George Birkbeck Hill ed., 1887).

## *C. Sweat of The Brow Copyright Standard*

Historically, copyright law often valued effort over creativity. In the nineteenth and early twentieth centuries, Anglo-American courts regularly embraced the sweat of the brow doctrine, granting copyright based on labor, skill or investment rather than creativity. Originating in English jurisprudence, *Kelly v. Morris* (1866) upheld protection for maps compiled through effort, despite inevitable similarities when compared with other compilations.[91] The House of Lords in *Walter v. Lane* (1900) extended protection to verbatim transcripts of speeches, reasoning that reporters’ labor in the transcription and publishing process warranted exclusivity.[92] In *University of London Press* (1916), Justice Peterson declared that “what is worth copying is prima facie worth protecting.”[93] U.S. courts likewise protected compilations of facts, as in *Jeweler’s Circular Publishing Co. v.*

---

[87] U.S. CONST. art. I, § 8, cl. 8.

[88] *See* Jessica D. Litman, *The Public Domain*, 39 EMORY L.J. 965, 966 (1990).

[89] Jessica Litman, *Lawful Personal Use*, 85 TEX. L. REV. 1871, 1880 (2007) (noting that the giant warehouse of authorship is preoccupied with the quantity of the creation and not with the quality of the consumption).

[90] Celia F. Matias, *Generative AI, Copyright and Emancipation: The Case of Digital Art*, 6 L., TECH. & HUM. 123, 125 (2024) (criticizing the utilitarian perspective on copyright for maximizing creative output regardless of whether it results in emancipation or hegemony).

[91] Kelly v. Morris (1866) 1 LR Eq. 697, 701 (Eng.) (“In the case of a dictionary, map, guide-book, or directory, when there are certain common objects of information which must, if described correctly, be described in the same words, a subsequent compiler is bound to set about doing for himself that which the first compiler has done.”); *see also* ISABELLA ALEXANDER, COPYRIGHT AND CARTOGRAPHY: HISTORY, LAW, AND THE CIRCULATION OF GEOGRAPHICAL KNOWLEDGE 245 (Hart Publ’g 2023).

[92] Walter v. Lane [1900] AC 539 (HL) (appeal taken from Eng.).

[93] Univ. of London Press Ltd. v. Univ. Tutorial Press Ltd. [1916] 2 Ch. 601 (UK).

*Keystone Publishing Co.* (1922), treating originality as the absence of copying rather than creativity.[94]

By mid-century, criticism of this approach mounted. Professor Zechariah Chafee (1945) warned against equating minimal effort with originality, and courts began shifting towards an expression-centered standard.[95] *Alfred Bell & Co. v. Catalda Fine Arts* (1951) defined original works as ones that “owe their origin” to the author,[96] echoing *Burrow-Giles Lithographic Co. v. Sarony* (1884).[97] Scholarship by Richard Ader (1952)[98] and Ronald Dworkin (1959)[99] urged a balance between independent creation and minimal creativity.

*Feist* (1991) decisively rejected the sweat of the brow doctrine, holding that copyright demands both independent creation and “a modicum of creativity.”[100] Subsequent common-law jurisdictions aligned with this standard: *CCH Canadian Ltd. v. Law Society of Upper Canada* (2004),[101] *Eastern Book Co. v. D.B. Modak* (India 2008),[102] and *IceTV Pty Ltd. v. Nine Network* (Australia 2009)[103] all required skill, judgment, and some creativity for a work to qualify as original. Under EU influence, the U.K. moved away from the skill, labor, and judgment test, and in *Football Dataco Ltd. v. Yahoo! UK Ltd.* (2012) the Court of Justice of the European Union (CJEU) required originality as “the author’s own intellectual creation.”[104] The EU also introduced a sui generis database right in 1996 to protect substantial investment in data gathering absent creativity,[105] a

---

[94] Jeweler’s Circular Publ’g Co. v. Keystone Publ’g Co., 281 F. 83, 86 (2d Cir. 1922).

[95] Zechariah Chafee Jr., *Reflections on the Law of Copyright: I*, 45 COLUM. L. REV. 503, 521 (1945).

[96] Alfred Bell & Co. v. Catalda Fine Arts, 191 F.2d 99, 102 (2d Cir. 1951).

[97] Burrow-Giles Lithographic Co. v. Sarony, 111 U.S. 53, 58 (1884).

[98] *See* Richard M. Ader, *The Problem of Originality in Copyright Law*, 7 N.Y.U. INTRAMURAL L. REV. 226, 393–95 (1952).

[99] Ronald Dworkin, *Originality in Copyright Law*, 39 B.U. L. REV. 526, 541 (1959).

[100] Feist Publ’ns, Inc. v. Rural Tel. Serv. Co., 499 U.S. 340, 345 (1991).

[101] CCH Canadian Ltd. v. Law Soc’y of Upper Can., [2004] 1 S.C.R. 339 (Can.).

[102] Eastern Book Co. v. D.B. Modak, [2008] 1 SCC 1, 40.

[103] *IceTV Pty Ltd. v Nine Network Austl. Pty Ltd*. [2009] HCA 14 (Austl.).

[104] Case C-604/10, Football Dataco Ltd. v. Yahoo! UK Ltd., ECLI:EU:C:2012:115, ¶15 (Mar. 1, 2012).

[105] Directive 96/9/EC, of the European Parliament and of the Council of 11 March 1996 on the Legal Protection of Databases, 1996 O.J. (L 77) 16, 20, 40 (Assessments in 2005

lower-tier right of shorter duration, akin in function to the U.S. misappropriation doctrine from *International News Service v. Associated Press* (1918) for time-sensitive news.[106]

While *Feist* formalized a creativity threshold, courts still sometimes use effort or investment as indirect indicators of authorship. As a result, sweat of the brow reasoning, though doctrinally repudiated, continues to exert influence under modern terminology.

## II. EXPRESSIVE NEUTRALITY

### *A. Personality Theory Justification of Copyright*

In his 1785 essay “Of the Injustice of Counterfeiting Books,” Immanuel Kant rejected a Lockean property-based justification for authors’ rights, recognizing instead only the author’s ownership in their thoughts.[107] Unauthorized reprinting, in his view, did not violate the author’s property but their right to determine who may act as their delegate in conveying their speech to the public, a “self authority.”[108] For Kant, a book was not a commodity but an act of communication, speaking directly to the reader.[109] This emphasis on intellectual and moral agency reflected Enlightenment ideals of a literate public,[110] shaping the public sphere.[111] German author Schiller, while observing that books conveyed ideas less directly than

---

and 2018 questioned the effectiveness of this regime); *see* EUROPEAN COMMISSION, FIRST EVALUATION OF DIRECTIVE 96/9/EC ON THE LEGAL PROTECTION OF DATABASES 24 (2005); EUROPEAN COMMISSION, EVALUATION OF DIRECTIVE 96/9/EC ON THE LEGAL PROTECTION OF DATABASES 5 (2018).

[106] Int’l News Serv. v. Associated Press, 248 U.S. 215, 239 (1918).

[107] Friedemann Kawohl, *Commentary on Kant’s Essay “On the Injustice of Reprinting Books” (1785)*, *in* PRIMARY SOURCES ON COPYRIGHT (1450–1900) (L. Bently & M. Kretschmer eds.).

[108] *Id.* at 4; *see* Kim Treiger-Bar-Am, *Kant on Copyright: Rights of Transformative Authorship*, 25 CARDOZO ARTS & ENT. L.J. 1059, 1075 (2008) (arguing that authors’ rights derive from authors’ autonomy, and indeed, autonomy of expression).

[109] Kawohl, *supra* note 107; *see* IMMANUEL KANT, THE METAPHYSICS OF MORALS 106 (Mary Gregor ed. & trans., Cambridge Univ. Press 1991) (1797).

[110] Kawohl, *supra* note 107.

[111] *See* Anne Barron, *Kant, Copyright and Communicative Freedom*, 31 L. & PHIL. 1, 25 (2012); *see also* JÜRGEN HABERMAS, THE STRUCTURAL TRANSFORMATION OF THE PUBLIC SPHERE: AN INQUIRY INTO A CATEGORY OF BOURGEOIS SOCIETY 14-26 (Thomas Burger & Frederick Lawrence trans., MIT Press 1989) (explaining the concept of “public sphere”).

speech, accepted the legitimacy of financial reward for writing,[112] as had long been the case for painters supported by patrons.[113]

Kant’s emphasis on autonomy, dignity, and moral agency influenced the development of the personality theory of copyright, which found fuller philosophical articulation in philosopher Hegel’s work.

For Hegel, property is not merely material wealth but a means for individuals to objectify their will and realize their personality in the external world.[114] Creative works embody the author’s intellect, effort, and unique expression, functioning as extensions of the self.[115] Using this view, copyright protects not a physical object but the intangible expression of the creator’s personality and free will.[116] Unlike physical property, which can be alienated without altering the self, a work remains inseparably connected to its author.[117]

Hegel’s conception of property is rooted in his account of “spirit” (*Geist*) as the unfolding of freedom,[118] with art serving to give sensuous expression to the character of that freedom.[119] True liberty lies not in mere independence but in the self-realization of rational will within the ethical order (*Sittlichkeit*) of family, civil society, and the state (*Objective Geist*).[120] Recognition of private property affirms that an individual’s claims align with the shared will, thereby enhancing collective freedom.[121] Thus, granting copyright both acknowledges the author’s personal imprint on the work and promotes societal freedom.[122] As Professor Margaret Radin observes, protecting creative works as extensions of personality enables “proper self-development” by safeguarding the author’s dignity,[123] autonomy,[124] and public recognition.[125]

---

[112] Kawohl, *supra* note 107.

[113] Caravaggio’s primary and most influential patron was Cardinal Francesco Maria del Monte. Del Monte was known for his patronage of the arts, welcomed Caravaggio into his household in Rome and provided him with financial support and artistic opportunities. *Caravaggio (Michelangelo Merisi)*, THYSSEN-BORNEMISZA MUSEO NACIONAL, https://www.museothyssen.org/en/collection/artists/caravaggio-michelangelo-merisi [https://perma.cc/CHY2-HAMJ] (last visited Oct. 14 2025); s*ee also* Marie Jacquelin Ladino, In the Graces of His Highness the Grand Duke: Caravaggio’s Roman Patron Del Monte as a Florentine Courtier and Agent (2009) (M.A. thesis, University of Maryland, College Park).

[114] *See* Stephen Houlgate, *Hegel’s Aesthetics*, *in* THE STANFORD ENCYCLOPEDIA OF PHILOSOPHY (Edward N. Zalta & Uri Nodelman eds., 2024).

[115] *See id.*

[116] *See id.*

[117] *See id.*

[118] *See* G.W.F. HEGEL, PHENOMENOLOGY OF SPIRIT (A.V. Miller trans., Oxford Univ. Press 1977).

[119] Houlgate, *supra* note 114.

[120] *See* G.W.F. HEGEL, PHILOSOPHY OF RIGHT § 257 (T.M. Knox trans., Oxford Univ. Press 1942) (1820). (“The state is the actuality of the ethical Idea.”).

The personality theory, dominant in continental European civil-law jurisdictions,[126] grounds moral rights such as attribution and integrity in this enduring bond between author and work.[127] These rights are typically inalienable, reflecting the belief that the author’s identity remains tied to the work even after its transfer.[128] Economic rights serve instrumentally to protect these moral rights.[129] The theory[130] presumes that the idiosyncrasies of the author manifest in the work,[131] and that diversity of personality produces diversity of expression. Denying protection on aesthetic or moral grounds would not only impoverish the cultural record but also deter creation by excluding certain personalities from participation.[132] Justice Holmes similarly attributed copyright’s originality threshold to “something irreducible” in the author’s personality, a personal imprint present even in modest works and warranting protection irrespective of artistic merit.[133]

---

[121] *See* Hughes, *supra* note 2, at 334.

[122] Hughes, *supra* note 2, at 334.

[123] Margaret Jane Radin, *Property and Personhood*, 34 STAN. L. REV. 957, 957–58 (1982).

[124] *See id.* at 957.

[125] *See id.* at 957.

[126] *See* MERGES, *supra* note 78, at 94.

[127] The moral rights of attribution and integrity were added at the Rome Revision of the Berne Convention in 1928. Berne Convention for the Protection of Literary and Artistic Works art. 6bis, July 24, 1971, 1161 U.N.T.S. 3 [hereinafter Berne Convention].

[128] *But see* Christopher S. Yoo, *Rethinking Copyright and Personhood*, 2019 U. ILL. L. REV. 1039, 1055 (2019) (arguing that neither Hegel’s nor Kant’s works support the idea that having a closer personal connection with a work is a necessary aspect of personality and that the interests of initial authors must be balanced against the contributions made by follow-on authors).

[129] *See generally* Margaret Ann Wilkinson & Natasha Gerolami, *The Author as Agent of Information Policy: The Relationship Between Economic and Moral Rights in Copyright*, 26 GOV’T INFO. Q. 321 (2009).

[130] *But see* David A. Simon, *Copyright’s Missing Personality*, 62 HOUS. L. REV. 993, 995–96 (2025) (criticizing personality theory for lacking a clear definition of “personality” and failing to adequately explain how an author’s personality is invested in their work or why this investment should warrant special legal protections).

[131] Certain works lend themselves better to express the personality of the author. Related, in the Fair Use test, courts distinguish between factual works (such as news reporting and historical accounts) and expressive works (such as poetry and painting). *See, e.g.*, Andy Warhol Found. for the Visual Arts, Inc. v. Goldsmith, 598 U.S. 508, 527 (2023) (“The fair use doctrine ‘permits courts to avoid rigid application of the copyright statute when, on occasion, it would stifle the very creativity which that law is designed to foster.’ The Act’s fair use provision, in turn, ‘set[s] forth general principles, the application of which requires

In contrast, common-law jurisdictions have historically emphasized Locke’s labor theory and its utilitarian implementation, focusing on economic incentives to promote creation.[134] By comparison, the personality theory regards copyright primarily as a safeguard for the enduring personal connection between author and work, benefiting not only the author but also the public, which gains access to and knowledge of authentic works,[135] thereby ensuring their stability.

## *B. History of Aesthetic Neutrality*

Copyright law incorporates the principle of aesthetic neutrality, instructing courts and administrative bodies not to make subjective judgments about the aesthetic value or cultural worth of a work,[136]

---

judicial balancing, depending upon relevant circumstances.’ Because those principles apply across a wide range of copyrightable material, from books to photographs to software, fair use is a ‘flexible’ concept, and ‘its application may well vary depending on context.’ For example, in applying the fair use provision, ‘copyright’s protection may be stronger where the copyrighted material . . . serves an artistic rather than a utilitarian function.’”). Factual works are given less copyright protection in scope because facts themselves are not protectable, only the original expression of those facts is. *See* 17 U.S.C. § 107(2).

[132] Wilkinson & Gerolami, *supra* note 129, at 26–27.

[133] *See* Bleistein v. Donaldson Lithographing Co., 188 U.S. 239, 249 (1903). *But see* WILLIAM M. LANDES & RICHARD A. POSNER, THE ECONOMIC STRUCTURE OF INTELLECTUAL PROPERTY LAW 66 (Harvard Univ. Press 2003) (contending that copyright’s purpose lies in economic efficiency and incentive creation, not in safeguarding authorial personality or autonomy).

[134] MERGES, *supra* note 78, at 94.

[135] Roberta R. Kwall, Copyright and the Moral Right: Is an American Marriage Possible?, 38 VAND. L. REV. 1, 5–16 (1985).

[136] *See* Hughes, *supra* note 2, at 308–10 (observing that there are no copyright statutory provisions that demand merit in individual cases, but that from a value-added perspective it still makes sense to grant copyright protection if there is a net gain for society of all the works created).

in relation to the eligibility of copyright.[137] This principle ensures that even works deemed ugly, kitschy, or lowbrow may be protected, so long as they meet the minimal threshold of originality. A related doctrine is ethical neutrality, which maintains that copyright should not depend on the moral content or message of a work, provided it is not illegal (e.g., contraband or incitement), which will be dealt with in the next section.[138]

Throughout the nineteenth century, Congress expanded copyright coverage to encompass more forms, such as music and visual art.[139] As a result, judges were increasingly called upon to assess whether these new formats deserved protection, often resorting to subjective judgments.[140] In 1903, the turning point came with *Bleistein*, in which Justice Holmes cautioned that judges untrained in art should not be final arbiters of artistic worth.[141] He warned against disqualifying works that appeal to uneducated audiences or fail to meet elite standards.[142] The Court held that the circus posters at issue were protectable under copyright, thus affirming aesthetic neutrality.[143] This decision discouraged courts from making content-based judgments and promoted a more inclusive vision of authorship. The Copyright Act of 1909 reinforced this stance by providing

---

[137] Professor Brian Frye argues that courts should apply the aesthetic nondiscrimination principle to both copyright protection and fair use. To reduce the scope of the derivative-work right, Frye advocates for an objective inquiry of transformativeness, where the court asks only whether the works are different, not whether the defendant’s work adds value. Brian L. Frye, *Aesthetic Nondiscrimination & Fair Use*, 3 BELMONT L. REV. 29, 47 (2016). Frye’s vision seems to be obstructed by the Supreme Court’s strengthening of the traditional view on the derivative-work right. *See Andy Warhol Found. for the Visual Arts, Inc. v. Goldsmith*, 598 U.S. 508, 526–51 (2023).

[138] *See infra* Part II.C.

[139] Copyright Act of 1831, ch. 16, § 1, 4 Stat. 436, 436 (adding musical compositions to protected subject matter); Copyright Act of 1870, ch. 230, §§ 86–111, 16 Stat. 198, 212–16 (expanding protection to works of fine art and transferring copyright functions to the Library of Congress); *see also* Robert Brauneis, *Understanding Copyright’s First Encounter with the Fine Arts: A Look at the Legislative History of the Copyright Act of 1870*, 71 CASE W. RSRV. L. REV. 585, 585 (2020).

[140] *See* Brauneis, *supra* note 139, at 585–86.

[141] Bleistein v. Donaldson Lithographing Co., 188 U.S. 239, 251 (1903) (“It would be a dangerous undertaking for persons trained only to the law to constitute themselves final judges of the worth of pictorial illustrations, outside of the narrowest and most obvious limits.”).

[142] *See id.*

[143] *See id.* at 248, 252.

protection to “all the writings of an author,”[144] regardless of artistic merit.

In 1983, in *Gracen v. Bradford Exchange*, Judge Richard Posner distinguished between legal and aesthetic originality.[145] Legal originality, as articulated in *Feist*, requires independent creation with a modicum of creativity.[146] Aesthetic originality, by contrast, concerns stylistic or artistic distinctiveness.[147] Posner noted that while realistic art may seem less original legally, it can still be aesthetically original.[148] In derivative works, he argued, the originality must be sufficient to constitute a new work,[149] a standard increasingly relevant in the era of gAI. Applying this argument to gAI, AI-generated images are trained on many copyrighted works, and therefore these derivative works need to be sufficiently different from the copyrighted works in the training data.

Aesthetic neutrality, also called aesthetic non-discrimination, asserts that copyright law should not weigh artistic quality.[150] Judges should not inquire whether art is highbrow or lowbrow,[151] or whether a design is kitsch or genius. As long as a work meets the originality threshold, it is eligible for protection.[152] *Feist* exemplifies the originality doctrine; *Bleistein* remains the landmark case for aesthetic neutrality.[153] In *Bleistein*, Justice Holmes emphasized that judges must avoid taste-based evaluations and recognized that public interest in a work can make this distinction for them as it can imply some aesthetic or educational value.[154]

---

[144] Copyright Act of 1909, 17 U.S.C. §§ 1–810 (1976).

[145] Gracen v. Bradford Exch., 698 F.2d 300, 304 (7th Cir. 1983).

[146] Feist Publ’ns, Inc. v. Rural Tel. Serv. Co., 499 U.S. 340, 346 (1991).

[147] *See Bleistein*, 188 U.S. at 251–52.

[148] *See Gracen*, 698 F.2d at 304.

[149] *See id.* at 304–05.

[150] *See Bleistein*, 188 U.S. at 251.

[151] *See, e.g.*, Matthias Leistner & Rebecca Jussen, *The Flattening of Creative Industries? A Closer Look at Copyright Protection of AI-Based Subject Matter and the Risk of Entertainment Bubbles*, ZEITSCHRIFT FÜR GEISTIGES EIGENTUM/INTELL. PROP. J. (forthcoming 2025) (manuscript at 13) (discussing legal protections for ‘lower level’ of more mundane, everyday use-oriented, ‘*creative*’ subject matter, such as Muzak, literary subject matter created for everyday use in subscription (‘flat-rate’) models.”).

[152] *See Feist*, 499 U.S. at 346.

[153] *See Feist*, 499 U.S. at 346; Bleistein v. Donaldson Lithographing Co., 188 U.S. 239, 251–52 (1903).

This principle supports expressive diversity and aligns with free speech values. The Berne Convention codifies aesthetic neutrality in Article 2(1) by requiring protection for all “literary and artistic works” without regard to form or merit.[155] It does this more explicitly in Article 5(2) by prohibiting formalities, or special conditions that would, for example, require works to be of a certain quality to be protected.[156]

In 2005, *Hyperion Records Ltd. v. Sawkins* reiterated this in the United Kingdom, showing that a work may be “complete rubbish” yet still eligible for protection.[157] Similarly, Recital 16 of Directive 2006/116/EC of European Union law states that merit or purpose should not be considered in copyright eligibility for photographs.[158]

Despite these commitments, aesthetic neutrality is not absolute. Courts sometimes invoke originality standards to indirectly pass judgment on a work’s creative merit.[159] For example, in *Satava v. Lowry*, the Ninth Circuit found that a jellyfish sculpture lacked sufficient originality, noting that its artistic elements were too conventional.[160] The Court’s analysis, though framed as an originality inquiry, veered into qualitative assessment. Similarly, in 2008, in *Meshwerks, Inc. v. Toyota Motor Sales U.S.A., Inc.*, the Tenth Circuit held that a digital wireframe model of a Toyota car was not protectable as it lacked original expression.[161] Though emphasizing output over process, the decision touched on the subjective nature of originality. According to *Bleistein*, as long as a work meets the minimal originality threshold, independent creation with a dash of creativity, its artistic merit should not be relevant.[162]

---

[154] *Bleistein*, 188 U.S. at 251–52.

[155] Berne Convention, *supra* note 127, at art. 2(1).

[156] Berne Convention, *supra* note 127, at art. 5(2).

[157] Hyperion Recs. Ltd. v. Sawkins [2005] EWCA (Civ) 565 [31] (Eng.).

[158] *See* Directive 2006/116/EC of the European Parliament and of the Council of 12 December 2006 on the Term of Protection of Copyright and Certain Related Rights, 2006 O.J. (L 372) 13 [hereinafter Directive 2006/116/EC].

[159] *See, e.g.*, Satava v. Lowry, 323 F.3d 805, 811–12 (9th Cir. 2003).

[160] *See id.* (explaining the jellyfish sculpture “lacks the quantum of originality needed to merit copyright protection”).

[161] Meshwerks, Inc. v. Toyota Motor Sales U.S.A., Inc., 528 F.3d 1258, 1268–69 (10th Cir. 2008).

The Visual Artists Rights Act (VARA) of 1990[163] presents a narrow exception to aesthetic neutrality.[164] VARA provides moral rights to creators of visual art (excluding digital works[165]) during the creator’s lifetime,[166] including the right to prevent destruction of works of “recognized stature.”[167] VARA does not provide a definition of “recognized stature.”[168] So far, courts have interpreted it as a two-pronged test, requiring that a work possess artistic merit and be acknowledged by experts or the artistic community.[169] In the

---

[162] *See* Bleistein v. Donaldson Lithographing Co., 188 U.S. 239, 250–51 (1903).

[163] The Visual Artists Rights Act (VARA), grants moral rights of attribution and integrity to certain visual artists. 17 U.S.C. § 106A(a). A “work of visual art” is a painting, drawing, print, or sculpture, existing in a single copy or a limited edition of 200 copies or fewer, signed and consecutively numbered by the author; or a still photographic image produced for exhibition purposes only, existing in a single copy or a limited edition of 200 or fewer, signed and consecutively numbered by the author. *Id.*§ 101. Before VARA, the United States only protected moral rights via a patchwork of federal and state laws, as well as industry customs and other forms of private ordering. *See* U.S. COPYRIGHT OFF., AUTHORS, ATTRIBUTION, AND INTEGRITY: EXAMINING MORAL RIGHTS IN THE UNITED STATES 3 (2019).

[164] *See* Justin Hughes, *American Moral Rights and Fixing the Dastar “Gap”*, 2007 UTAH L. REV. 659, 672 (2007).

[165] *See* 17 U.S.C. § 101 (listing exceptions to definition of “work of visual art”).

[166] Visual artists covered under VARA can invoke their moral rights during their lifetime. 17 U.S.C. § 106A(d)(1). Refik Anadol trained an AI model on 138,151 pieces of metadata (from “digital archives and publicly available resources”) from the Museum of Modern Art (MoMA) in New York to generate the animation *Unsupervised*, which was exhibited in MoMA from November 19, 2022 to October 29, 2023, and from which fragments were sold as NFTs. *Unsupervised — Machine Hallucinations — MoMA*, REFIK ANADOL, https://refikanadol.com/works/unsupervised/ [https://perma.cc/UDG2-LMPM] (last visited Oct. 1, 2025); *see also* Ben Davis, *An Extremely Intelligent Lava Lamp: Refik Anadol’s A.I. Art Extravaganza at MoMA Is Fun, Just Don’t Think About It Too Hard*, ARTNET (Jan. 22, 2023), https://news.artnet.com/art-world/refik-anadol-unsupervised-moma-2242329 [https://perma.cc/5XG9-HEMW].

[167] 17 U.S.C. § 106A(a)(3)(B). *See generally* Christopher J. Robinson, Note, *The “Recognized Stature” Standard in the Visual Artists Rights Act*, 68 FORDHAM L. REV. 1935 (2000) (providing background on VARA’s generous yet restraining “recognized structure” provision).

[168] In its April 2019 report, the U.S. Copyright Office recommended Congress issue clearer guidance on how courts should interpret the “recognized stature” requirement, and specifically highlighted the value of consulting a more inclusive range of sources. U.S. COPYRIGHT OFF., *supra* note 163, at 77–81.

[169] Carter v. Helmsley-Spear, Inc., 861 F. Supp. 303, 325 (S.D.N.Y. 1994) (articulating visual artists must show: “(1) that the visual art in question has ‘stature,’ *i.e.* is viewed as

“5Pointz” case, Judge Frederic Block accepted expert testimony to determine which graffiti works met this threshold.[170] This involved testimony from art curators and experts, as aesthetic and epistemic gatekeepers, that certain murals were of high artistic quality and had received recognition in articles, social media, or the art community.[171] The Second Circuit affirmed that two-pronged definition, making qualitative evaluations that “high quality, status, or caliber” are essentially judgments of artistic merit, and that “recognized” means that merit is validated by others.[172] This is not compatible with the aesthetic neutrality doctrine, but it is limited to a narrow pocket of cases regarding visual art in the context of moral rights, specifically the right against the destruction of art.[173]

Although VARA only applies to moral rights and not initial copyrightability, it has introduced qualitative language into the broader copyright discourse.[174] The useful articles doctrine provides another battleground.[175] U.S. law excludes utilitarian features of useful objects from copyright but allows protection for artistically separable elements.[176] In *Esquire v. Ringer* (1978), light fixtures were denied protection as industrial designs.[177] The Supreme Court revisited this issue in *Star Athletica, L.L.C. v. Varsity Brands, Inc.* (2017), adopting a separability test focused solely on whether the artistic elements qualify independently for protection without making aesthetic judgments. [178] If the useful articles doctrine[179] were

---

meritorious, and (2) that this stature is ‘recognized’ by art experts, other members of the artistic community, or by some cross-section of society”), *rev’d & vacated in part, aff’d in part*, 71 F.3d 77 (2d Cir. 1995).

[170] Cohen v. G & M Realty L.P., 988 F.Supp.2d 212, 220–23 (E.D.N.Y. 2013).

[171] *See* Cohen v. G & M Realty L.P., 320 F.Supp.3d 421, 439–40 (E.D.N.Y. 2018) (finding that 45 out of 49 works met the threshold).

[172] Castillo v. G&M Realty L.P., 950 F.3d 155, 166, 169 (2d Cir. 2020).

[173] *See, e.g.*, Castillo v. G & M Realty L.P., 950 F.3d 155, 168 (2d Cir. 2020).

[174] *See id.*

[175] *See* Tyler T. Ochoa, *What Is a “Useful Article” in Copyright Law After Star Athletica?*, 166 U. PA. L. REV. 105, 106 (2017); *see also* NINTH CIR. JURY INSTRUCTIONS COMM., MANUAL OF MODEL CIVIL JURY INSTRUCTIONS FOR THE DISTRICT COURTS OF THE NINTH CIRCUIT 506 (2025) (explaining the Useful Articles/Functional Elements provision of 17 U.S.C. § 101).

[176] *See* Ochoa, *supra* note 175.

[177] *See* Esquire, Inc. v. Ringer, 591 F.2d 796, 798–99 (D.C. Cir. 1978).

[178] Star Athletica, L.L.C. v. Varsity Brands, Inc., 580 U.S. 405, 424 (2017).

[179] *See* Star Athletica, 580 U.S. at 444–45 (Breyer, J., dissenting).

applied retro-actively, this would disqualify ready-made works such as Marcel Duchamp’s snow shovel *In Advance of the Broken Arm*, signed by the artist with “from Marcel Duchamp 1915” painted on the handle,[180].

Thus, while aesthetic neutrality remains a cornerstone of modern copyright doctrine, it coexists with areas where qualitative evaluation persists, sometimes explicitly, as in VARA, and sometimes indirectly, as in originality jurisprudence.[181] For instance, while a court will not explicitly argue that a painting is disagreeable and undeserving of copyright protection, it might argue that the painting consists entirely of a common symbol or shape, and therefore does not deserve to be protected under copyright for lack of originality. In the same vein, the idea-expression distinction or the doctrine of *scènes à faire* can shade into a judgment about minimal creativity.[182] As applied in the United States, the doctrine of *scènes à faire* establishes that if elements of an image flow naturally and necessarily from a given concept, then the choice cannot be claimed as original.[183] The line between this kind of lack of creativity and lack of artistic merit can be opaque.[184]

## *C. History of Ethical Neutrality*

In the early nineteenth century, English chancery courts routinely withheld protection from works deemed immoral or irreligious on public-policy grounds.[185] Lord Chancellor Eldon denied relief for works he considered seditious or blasphemous, including Lord Byron’s *Cain*,[186] a stance other judges extended to Byron’s

---

[180] *See Readymade*, TATE, https://www.tate.org.uk/art/art-terms/r/readymade [https://perma.cc/VG6Q-YGRN] (last visited Oct. 1, 2025).

[181] *Id.* at 424–25.

[182] Bill Diodato Photography, L.L.C. v. Kate Spade, L.L.C., 388 F. Supp. 2d 382, 392 (S.D.N.Y. 2005).

[183] *Id.*

[184] *See id.*

[185] *See* Jim Gibson, *Copyright as Censorship – Part I*, MEDIA INST. (Dec. 22, 2009), https://www.mediainstitute.org/2009/12/22/copyright-as-censorship-part-i/ [https://perma.cc/SKM7-A987].

[186] 5 LORD BYRON, *Cain: A Mystery*, *in* THE WORKS OF LORD BYRON 213–75 (Earnest Hartley Coleridge ed., 1901) (1821) (ebook).

*Don Juan*.[187] In 1836, Justice Joseph Story, in his *Commentaries on Equity Jurisprudence*, likewise maintained that copyright could not subsist in works that were clearly irreligious, immoral, libelous, or obscene.[188]

While early American courts were less concerned with libel and sedition than their British counterparts, they adopted similar attitudes toward obscenity.[189] In *Martinetti v. Maguire* (1867), Judge Matthew Paul Deady denied copyright to the play *The Black Crook*, holding that it was a mere spectacle rather than a “dramatic composition” suited for public performance under the Copyright Clause.[190] Judge Deady emphasized that the constitutional basis for copyright was to promote the progress of science and useful arts,[191] not the fine arts.[192] As Professor Barton Beebe noted, intellectual property law in the United States has long struggled to reconcile this utilitarian foundation with the need to acknowledge aesthetic expression.[193] Judge Deady analogized obscene dramatic works to inventions designed to facilitate crime, holding that both should be denied protection.[194] This rationale informed later efforts such as the Comstock laws of 1872–73, which aimed to suppress vice by banning the distribution of alleged immoral materials, including contraceptives and sex education.[195]

---

[187] LORD BYRON, DON JUAN 133 (Halifax, Milner & Sowerby 1837) (1819) (ebook).

[188] 2 JOSEPH STORY, COMMENTARIES ON EQUITY JURISPRUDENCE 124 (Isaac F. Redfield ed., Little, Brown, & Co., 10th ed. 1870) (1836).

[189] *See* Gibson, *supra* note 185.

[190] Martinetti v. Maguire, 16 F. Cas. 920, 922–23 (C.C.D. Cal. 1867) (No. 9,173). *But see* Edward S. Rogers, *Copyright and Morals*, 18 MICH. L. REV. 390, 398 (1920) (stating that the play “would probably bore a sophisticated modern audience, but would scarcely shock them. It would only make the tired business man tireder”); Zechariah Chafee, Jr., *Coming into Equity with Clean Hands*, 47 MICH. L. REV. 1065, 1066 (1949) (lamenting that “Judge Deady was born too soon to read the opinion of Justice Holmes upholding the copyright in lithographs of circus women whitened to resemble statues”).

[191] U.S. CONST. art. I, § 8, cl. 8.

[192] *See Martinetti*, 16 F. Cas. at 922; *see also* Barton Beebe, *Bleistein, The Problem of Aesthetic Progress, and the Making of American Copyright Law*, 117 COLUM. L. REV. 319, 325 (2017).

[193] Beebe, *supra* note 192.

[194] *Martinetti*, 16 F. Cas. at 922.

[195] *See* Post Office Consolidation Act of 1872, ch. 335, § 148, 17 Stat. 283, 302; Comstock Act of 1873, ch. 258, § 1, 17 Stat. 598, 598.

In *Richardson v. Miller* (1877), Justice Shepley held that protection should be withheld only from works inherently immoral or usable solely for illegal purposes.[196] Easton Drone’s 1879 treatise similarly argued that obscene or morally harmful works should be excluded from copyright,[197] a view later endorsed by commentators such as Dan Schneider.[198] In *Broder v. Zeno Mauvais Music Co.*,[199] the court denied protection to the song “Dora Dean” on grounds of immorality,[200] then tied to a now-antiquated objection, though its association with racial caricatures and blackface performances is today recognized as far more disturbing.[201]

Despite the text of the 1909 Copyright Act that “all the writings of an author” were protected, courts professed neutrality toward the artistic value of legitimate works.[202] In practice, however, judges continued to conflate aesthetic and moral considerations.[203] This set the stage for further ethical gatekeeping. However, by the 1970s, legal views on obscenity began to shift. The Comstock laws were gradually narrowed.[204] Finally, in the 1979 case *Mitchell v. Cinema Adult Theater*, Judge John Cooper Godbold of the Fifth Circuit rejected the use of obscenity as an affirmative defense in copyright infringement.[205] He held that the Copyright Act includes no bar against protecting obscene works.[206] This decision, alongside *Bleistein*,[207] affirmed what this author calls “expressive neutrality,” combining aesthetic and ethical neutrality.

---

[196] Richardson v. Miller, 20 F. Cas. 722, 723 (C.C.D. Mass. 1877) (No. 11,791).

[197] EASTON S. DRONE, A TREATISE ON THE LAW OF PROPERTY IN INTELLECTUAL PRODUCTIONS IN GREAT BRITAIN AND THE UNITED STATES 185 (Little, Brown & Co. 1879) (“The protection of the law will not be extended to a publication which is obscene, or has a positive immoral tendency.”).

[198] Dan W. Schneider, *Authority of the Register of Copyrights to Deny Registration of a Claim to Copyright on the Ground of Obscenity*, 51 CHI.-KENT L. REV. 691, 694 (1975).

[199] Broder v. Zeno Mauvais Music Co., 88 F. 74, 78 (C.C.N.D. Cal. 1898).

[200] *Broder v. Zeno Mauvais Music Co., 88 F. 74, (C.C.N.D. Cal. 1898)*, GW LAW BLOG, https://blogs.law.gwu.edu/mcir/case/broder-v-zeno-mauvais-music-co/ [https://perma.cc/9WAS-3CM9].

[201] *Compare Dora Dean, The Sweetest Gal You Ever Seen*, GW LAW COPYRIGHT INFRINGEMENT RES., https://bpb-us-w2.wpmucdn.com/blogs.law.gwu.edu/dist/a/4/files/2018/12/DoraDean-upaiwx.pdf [https://perma.cc/4829-Z3HQ] (complaining work), *with Ma Angeline, Greatest Coon Song of the Age*, GW LAW COPYRIGHT INFRINGEMENT RES., https://bpb-us-w2.wpmucdn.com/blogs.law.gwu.edu/dist/a/4/files/2023/04/Ma-Angeline.pdf [https://perma.cc/3TBA-WGA8] (defending work). In their time, the publishers of the complaining work and also the defending work, both gave the racist and offensive description to these songs: “Biggest Coon Songs,” and the songs that caricatured people of color were written and performed by white people in blackface. Then again, Elea Proctor, Professor in the Department of African American and African Studies argued that Dean “successfully navigated stereotypes of Black women’s femininity, sexuality, and morality in her performances of ‘coon songs’ and, in the process, subverted stereotypes of Black life, romance, and vocal sound.” Elea Proctor, *Dora Dean and the Performance of Black Womanhood in the “Coon Song” Craze*, 18 J. SOC’Y AM. MUSIC 383–404 (2024).

[202] Copyright Act of 1909 § 4.

[203] *See e.g.*, United States v. Kennerley, 209 F. 119, 120–21 (S.D.N.Y. 1913).

# III. Sweat of The Brow Returns in The Era of gAI

## *A. Labor and Utilitarian Theories in Times of gAI*

### 1. Labor Theory

Applying the labor theory to gAI requires recognizing the division of labor among three distinct actors in a multi-stage supply chain.[208] First are the human authors of the underlying source materials, both copyrighted and those in the public-domain, whose creative labor forms the foundation of training datasets.[209] Second are the AI developers, who contribute technical labor by designing, training, and fine-tuning LLMs, including tokenization,[210] embedding,[211] optimization, and post-training alignment to meet safety and legal standards.[212] Third are the end users, who supply prompts, parameter instructions, and curation to generate outputs.[213] As discussed in Part I.A,[214] the labor-mix thesis fits well when a human author combines intellectual labor with pre-existing material, but LLMs rarely conform to this model. Developers who rely exclusively on licensed works are rare,[215] and most contributing authors receive no compensation.[216] Moreover, the patterns internalized by the LLMs from millions of works,[217] combined with the “personality” shaped by developer-level design choices, significantly limit the extent to which user-generated outputs can be considered independently created.[218]

---

[204] *See* Roe v. Wade, 410 U.S. 113, 164–65 (1973) (nullifying restrictions on abortion-related content).

[205] Mitchell Bros. Film Grp. v. Cinema Adult Theater, 604 F.2d 852, 863 (5th Cir. 1979), *cert. denied*, 445 U.S. 917 (1980).

[206] *Id.*

[207] Bleistein v. Donaldson Lithographing Co., 188 U.S. 239, 252 (1903).

[208] Venkatesh Balavadhani Parthasarathy et al., The Ultimate Guide to Fine-Tuning LLMs from Basics to Breakthroughs 8–10 (Oct. 30, 2024) (unpublished manuscript) (on file with the Fordham Intellectual Property, Media & Entertainment Law Journal).

[209] *Id.*

[210] *Id.* at 11, 95.

[211] *Id.* at 55.

[212] *Id.* at 12–13.

[213] *Id.* at 13–14.

[214] *See supra* Part I.A.

### a) Two Provisos

#### i. “Enough, and as Good”

Can Locke’s “enough and as good” proviso be extended from tangible natural resources to the intangible realm of copyrighted works under these changed circumstances?[219] LLM developers might contend that copyrighted and public domain works together constitute a cultural commons, and that training on such works does not diminish their availability to others; the works remain “as good” for subsequent use.[220] Yet this reasoning overlooks that LLM-based outputs may compete directly with the originals, eroding their economic and cultural value.[221] Just as over-appropriation of land can threaten survival, large-scale appropriation of copyrightable works by AI-service providers may undermine the viability of human creators in the cultural sphere.[222] While AI-generated works are non-rivalrous and infinitely reproducible, Locke’s proviso concerns not only physical scarcity but also access and opportunity.[223] If AI-driven production monopolizes themes, genres, or audience attention on the market, it may fail to leave “enough and as good” in functional terms, even where the underlying material remains.

---

[215] *See* U.S. COPYRIGHT OFF., *supra* note 14, at 25–26.

[216] *See U.S. Copyright Office Releases Part 3 of AI Report: What Authors Should Know*, THE AUTHORS GUILD (2023), https://authorsguild.org/news/us-copyright-office-ai-report-part-3-what-authors-should-know [https://perma.cc/8KFS-Y44M].

[217] Parthasarathy et al., *supra* note 208, at 12.

[218] *See* Shlomit Yanisky-Ravid & Luis Antonio Velez-Hernandez, *Copyrightability of Artworks Produced by Creative Robots and Originality: The Formality-Objective Model*, 19 MINN. J.L. SCI. & TECH. 1, 17 (2018) (“When the computer produces most of the output independently and creatively, without copying or infringing on other authors’ rights, then it is less likely that the owner might be considered as the original source of the work.”). *See generally* Parthasarathy et al., *supra* note 208.

[219] Helga Varden, *The Lockean ‘Enough-and-as-Good’ Proviso: An Internal Critique*, 9 J. MORAL PHIL. 410, 435 (2012).

[220] *See id*. at 418.

[221] *See* Kadrey v. Meta Platforms, Inc., No. 23-cv-03417-VC, slip op. at 4 (N.D. Cal. June 25, 2025).

### ii. “Non-Spoilage”

This author contends that copyrighted works are not part of the intellectual commons and that AI-service providers who scrape, copy, and tokenize such works for training cannot rely on the affirmative defense of fair use. Some may argue that withholding hundreds of millions of copyrighted works from LLM training squanders AI’s potential to address pressing, non-profitable transnational challenges. AI could advance scientific research, healthcare, governance, economic development, and neuroscience over the next five to ten years,[224] but such benefits require broad, multidisciplinary training datasets. Nevertheless, its capabilities must not be overstated: AI does not “understand”; [225] it identifies statistical patterns in data. Without exposure to scientific literature, equations, and experimental results, it lacks the conceptual scaffolding necessary for genuine scientific reasoning,[226] unlike humans, who infer causality[227] and build upon millennia of accumulated knowledge. Scaling laws confirm that performance improves with larger datasets,[228] and declines in their absence.[229] These realities do not, however, justify use without compensating creators;[230] AI developers can and increasingly do license copyrighted works for training,[231] a trend likely to accelerate as litigation against AI-service providers proliferates.[232]

---

[222] *See* Madoc Wade, *Is AI a Threat to Human Creativity?*, UNIV. OXFORD INST. FOR ETHICS IN AI, https://www.oxford-aiethics.ox.ac.uk/ai-threat-human-creativity [https://perma.cc/4TP6-UERK] (last visited Oct. 26, 2025).

[223] *See id. See generally* Varden, *supra* note 219.

[224] Dario Amodei, *Machines of Loving Grace: How AI Could Transform the World for the Better*, DARIO AMODEI BLOG (Oct. 2024), https://www.darioamodei.com/essay/machines-of-loving-grace [perma.cc/TN7Q-ERGV].

[225] Emily M. Bender et al., *On the Dangers of Stochastic Parrots: Can Language Models Be Too Big?*, CONF. ON FAIRNESS, ACCOUNTABILITY, & TRANSPARENCY (FACCT ‘21) 610, 611 (2021); *see also* Damien Kopp, *The Illusion of Intelligence: Why LLMs Are Not The Thinking Machines We Hope For*, KONCENTRIK (Mar. 31, 2025), https://www.koncentrik.co/p/the-illusion-of-intelligence-why [https://perma.cc/7MFE-SG8H].

[226] *E.g.*, Kopp, *supra* note 225 (explaining that AI does not have the embodied, trial-and-error, intuition-based process that human scientists use).

[227] Kopp, *supra* note 225.

---

[228] Kari Briski, *How Scaling Laws Drive Smarter, More Powerful AI*, NVIDIA (Feb. 12, 2025), https://blogs.nvidia.com/blog/ai-scaling-laws/ [https://perma.cc/MM42-VY34]; *see also*, Jordan Hoffmann et al., Training Compute-Optimal Large Language Models 4 (Mar. 29, 2022) (unpublished manuscript) (on file with the Fordham Intellectual Property, Media & Entertainment Law Journal) (making clear that three variables are relevant and arguing that given a fixed compute budget, the performance will be better if one trains a smaller model on more tokens, than a larger model on less tokens).

[229] Daochen Zha et al., Data-centric Artificial Intelligence: A Survey 1 (Mar. 17, 2023) (unpublished manuscript) (on file with the Fordham Intellectual Property, Media & Entertainment Law Journal) (explaining the importance of the availability of abundant and high-quality data for building machine learning models).

[230] Shira Perlmutter, as Register of Copyrights and Director of the US Copyright Office wrote: “When a model is deployed for purposes such as analysis or research—the types of uses that are critical to international competitiveness—the outputs are unlikely to substitute for expressive works used in training. But making commercial use of vast troves of copyrighted works to produce expressive content that competes with them in existing markets, especially where this is accomplished through illegal access, goes beyond established fair use boundaries.” U.S. COPYRIGHT OFF., *supra* note 14, at 107 (discussing traceability, provenance, and auditability requirements for training data and outputs).

[231] *See* Alexandra Bruell, *Amazon to Pay New York Times at Least $20 Million a Year in AI Deal*, WSJ (July 30, 2025), https://www.wsj.com/business/media/amazon-to-pay-new-york-times-at-least-20-million-a-year-in-ai-deal-66db8503?st=YjsSCc&reflink=desktopwebshare_permalink (on file with the Fordham Intellectual Property, Media & Entertainment Law Journal); Alexandra Bruell et al., *OpenAI, WSJ Owner News Corp Strike Content Deal Valued at Over $250 Million*, WSJ (May 22, 2024), https://www.wsj.com/business/media/openai-news-corp-strike-deal-23f186ba?st=CbZDQM&reflink=desktopwebshare_permalink (on file with the Fordham Intellectual Property, Media & Entertainment Law Journal).

[232] *See* Edward Lee, *Strike 3 Holdings Sues Meta for Copyright Infringement of Adult Videos, Including Alleged Use to Train AI Model*, CHAT GPT IS EATING THE WORLD (July 26, 2025), https://chatgptiseatingtheworld.com/2025/07/26/strike-3-holdings-sues-meta-for-copyright-infringement-of-adult-videos-including-alleged-use-to-train-ai-model/ [https://perma.cc/TG6E-8MV7] (“This lawsuit raises the total number of U.S. copyright lawsuits against AI companies to 48.”).

### 2. Utilitarian Theory

In principle, gAI does not have intrinsic incentives.[233] To attribute incentives to the gAI reflects an anthropomorphic projection of intentionality.[234] However, LLM designers can impose artificial incentives through the training objectives, for example, producing the most probable next token and reward functions during further development via reinforcement learning from human feedback (RLHF).[235] RLHF would add a reward signal to align the LLM with human preferences.[236] Multi-agent systems may be set up with explicit reward functions that simulate goals.[237] But none of these categories are true incentives in the motivational sense, but mere mathematical optimizations.[238] Even without true incentives, gAI may start to exhibit emerging behavioral patterns. This is because the training data reflects goal-driven human texts, which have led to persuasion, planning, and deception.[239]

Is copyright’s purpose to reward only human creativity, or to encourage production of creative works regardless of origin? If it is the objective to fill the giant warehouse of copyright with human expressive works,[240] then giving incentives to gAI does not make sense. If it does not matter whether the origin is human or not, then it would make sense to give the incentive to AI to generate more products. An optimal model would be one in which AI fosters greater human creation and limits AI generation, ideally within a cooperative human-AI framework, potentially achievable with future brain-computer interface (BCI) technologies.[241]

---

[233] Kopp, *supra* note 225 (“LLMs don’t want anything. They don’t set goals. They don’t reflect on failure. They don’t try again. They don’t question. They don’t have intentionality.”).

[234] *See id.*

[235] Dave Bergmann, *What Is Reinforcement Learning From Human Feedback (RLHF)?*, IBM, https://www.ibm.com/think/topics/rlhf [https://perma.cc/7SLE-89PC] (last visited Oct. 21, 2025).

[236] *See id.*

[237] *See id.*

[238] *See id.*

[239] *Agentic Misalignment: How LLMs Could Be Insider Threats*, ANTHROPIC (June 20, 2025), https://www.anthropic.com/research/agentic-misalignment [https://perma.cc/7VPX-W82A] (evaluating how LLMs appear to pursue self-preservation, resource acquisition and even user manipulation due to goal pursuit in data). The deception phenomenon in AI was already observed in 2024. Alexander Meinke, et al., Frontier Models are Capable of In-Context Scheming 1 (Jan. 14, 2025) (unpublished manuscript) (on file with the Fordham Intellectual Property, Media & Entertainment Law Journal). However, deception by the LLM is not consciousness; “[i]t’s a mirror—an eerie simulation of strategy, driven not by will but by reward gradients.” Kopp, *supra* note 225.

[240] Litman, *supra* note 88.

## *B. Jurisprudence on gAI With Sweat of The Brow Language*

gAI gained prominence after Vaswani et al.’s 2017 paper “Attention Is All You Need,” which introduced the transformer architecture, enabling “self-attention”[242] for long-range context, scalable large-language-model pre-training, and multi-modal generation across text, images, audio, and video.[243] These systems mimic human creation but draw on vast tokenized datasets, including unauthorized copyrighted works, processed computationally rather than inspired by human thought.[244] Beyond unlicensed ingestion and questions of author compensation, a central issue is authorship: when AI produces creative works in response to prompts, must there be a threshold of human creativity, or are such works merely algorithmic compilations of prior materials? Such questions are forcing courts and copyright offices worldwide to reconsider the meaning of originality in the age of gAI.[245] In doing so, it seems some courts might have effectively resurrected some sweat of the brow reasoning, albeit in updated form.

If a human demonstrates substantial effort, skill, or “intellectual input” in producing AI-generated content, that may suffice for authorship even when the AI performs most of the creative work. In *Li v. Liu* (Beijing Internet Court 2023),[246] concerning the Stable

---

[241] *See infra* Part V.

[242] Ashish Vaswani et al., Attention Is All You Need 2 (Aug. 2, 2023) (unpublished manuscript) (on file with the Fordham Intellectual Property, Media & Entertainment Law Journal).

[243] Peng Xu, et al., Multimodal Learning with Transformers: A Survey 1 (May 10, 2023) (unpublished manuscript) (on file with the Fordham Intellectual Property, Media & Entertainment Law Journal).

[244] *See id.*

[245] Sarah Lim, *Copyright Law in the Age of AI: Navigating Authorship, Infringement, and Creative Rights*, NEW YORK STATE BAR ASS’N (June 20, 2025), https://nysba.org/copyright-law-in-the-age-of-ai-navigating-authorship-infringement-and-creative-rights/ [https://perma.cc/L64A-HLYT].

[246] Li v. Liu, *supra* note 45.

Diffusion-generated image “Tenderness Sent by the Spring Breeze,” the court applied Article 3 of China’s Copyright Law,[247] requiring fixation, originality, and “intellectual achievement.”[248] It found that Li’s conception, prompt design, parameter settings, and iterative refinement, 20 positive prompts, and 120 negative prompts constituted sufficient “intellectual inputs.”[249] While invoking creativity through “aesthetic choice” and “personal judgment,”[250] the decision also reflected sweat of the brow reasoning, treating extensive prompting and curation as substitutes for expressive human authorship.[251] The court framed this as policy to incentivize creation with AI tools and foster AI’s development,[252] echoing historical arguments that sweat of the brow protection encouraged cartographers and compilers.[253] Although one might argue that neither the perceived intelligence of the work nor the level of effort should determine protection, the decision suggested that authorship can be established in the process as much as in the final expression,[254] with the presiding judge emphasizing the need to provide “clear guidance for future innovators in the AI industry.”[255]

Long before the advent of gAI, the U.K. addressed authorship of computer-generated works in Section 9(3) of the *Copyright, Designs*

---

[247] *Copyright Law of the PRC (2021 Version)*, CHINA L. TRANSLATE (Nov. 12, 2020) https://www.chinalawtranslate.com/en/Copyright-Law-of-the-PRC-(2021-Version)/ (on file with the Fordham Intellectual Property, Media & Entertainment Law Journal).

[248] Li v. Liu, *supra* note 45, at 12.

[249] Li v. Liu, *supra* note 45, at 13.

[250] Li v. Liu, *supra* note 45, at 13.

[251] *See* Li v. Liu, *supra* note 45, at 13.

[252] Li v. Liu, *supra* note 45, at 15. The Beijing Internet Court is acting to conform China’s policy to promote AI competitiveness and widespread adoption of AI technology in society embedded in comprehensive regulation. *See* Matt Sheehan, *China’s AI Regulations and How They Get Made*, CARNEGIE ENDOWMENT FOR INT’L PEACE (July 10, 2023), https://carnegieendowment.org/2023/07/10/china-s-ai-regulations-and-how-they-get-made-pub-90117 [https://perma.cc/9GFC-GHRK].

[253] *See generally* David B. Wolf, *New Landscape in the Copyright Protection for Maps: Mason v. Montgomery Data, Inc.*, 40 J. COPYRIGHT SOC’Y U.S.A. 401 (1993).

[254] *See* Li v. Liu, *supra* note 45, at 13.

[255] A copy of the broadcasted hearing (in Mandarin Chinese) is available online. Dongqingbailuo (冬青白萝), Tingshen Lubo: Guonei Shouli AI Huihua Banquan Jiufen An (庭审录播：国内首例AI绘画版权纠纷案) [Trial Recording: China’s First AI Painting Copyright Dispute Case], BILIBILI (Aug. 24, 2023), https://www.bilibili.com/video/BV1iz4y1T7Q1/ [https://perma.cc/5QZK-A3XZ].

*and Patents Act* (1988).[256] It provides that where a work is produced by a computer “in circumstances such that there is no human author,” the author is deemed to be “the person by whom the arrangements necessary for the creation of the work are undertaken.” [257] This effectively grants authorship, and thus copyright, to the arranger, even if they did not determine the expressive details. The provision has never been tested in court, leaving unclear whether originality is required.[258] In the U.S., this approach is unavailable, as illustrated by Dr. Stephen Thaler’s failed attempts to register “A Recent Entrance to Paradise” and claim copyright in an autonomously generated image.[259] Similarly, the Municipal Court of Prague held that a DALL-E-generated image of two hands shaking lacked a human author and was therefore ineligible for copyright protection. [260]

With the rise of gAI, the U.K.’s framework functions as a ready-made sweat of the brow rule by rewarding the person who arranged, prompted, or otherwise facilitated creation without requiring creative spark, albeit with a shorter term of protection (50 years from creation).[261] Recent consultations have debated whether to repeal

---

[256] Copyright, Designs and Patents Act, 1988, § 9(3) (U.K.).

[257] *Id.*

[258] Patrick Russell Goold, *The Curious Case of Computer-Generated Works under the Copyright, Designs and Patents Act 1988*, 2 IPQ 120-29 (2021); *see also* Matt Blaszczyk, *Contradictions of Computer-Generated Works’ Protection*, KLUWER COPYRIGHT BLOG (Nov. 6, 2023), https://copyrightblog.kluweriplaw.com/2023/11/06/contradictions-of-computer-generated-works-protection/ [https://perma.cc/6P8D-H6LT]; Andres Guadamuz, *What’s Going On with AI Copyright Authorship?* TECHNOLLAMA (Feb. 8, 2025), https://www.technollama.co.uk/whats-going-on-with-ai-copyright-authorship [https://perma.cc/WBJ7-83UD]; Yelena Ambartsumian & Maria T. Cannon, *Why the Obsession with Human Creativity? A Comparative Analysis on Copyright Registration of AI-Generated Works*, HARV. INT’L L.J. (Feb. 21, 2025), https://journals.law.harvard.edu/ilj/2025/02/why-the-obsession-with-human-creativity-a-comparative-analysis-on-copyright-registration-of-ai-generated-works/ [https://perma.cc/QDB6-WD3S].

[259] Thaler v. Perlmutter, 687 F. Supp. 3d 140, 146 (D.D.C. 2023).

[260] Obvodní soud pro Prahu dne 6.12.2023 [District Court for Prague Dec. 6, 2023] sp.zn. 15 C 32/2023-16 (Czech); *see also* Vojtěch Chloupek & Martin Taimr, *Czech Court Denies Copyright Protection of AI-Generated Work in First Ever Ruling*, BIRD & BIRD (May 29, 2024), https://www.twobirds.com/en/insights/2024/czech-republic/czech-court-denies-copyright-protection-of-ai-generated-work-in-first-ever-ruling [https://perma.cc/4YL8-DU8K].

[261] Copyright, Designs and Patents Act, § 9(3).

Section 9(3) to align with the human-authorship norm or retain it as a pragmatic tool for AI outputs.[262] By contrast, the Beijing Internet Court, the U.S. Copyright Office, U.S. courts, and the Czech Municipal Court adhere to a strict human-authorship requirement.[263] Yet even here, sweat of the brow logic lingers.[264]

The U.S. Copyright Office requires proof that AI-assisted products contain sufficiently creative human expression and that the AI served merely as a tool.[265] In its 2023 policy guidance, it warned that works will be refused if the AI’s contributions are more than *de minimis* unless the human demonstrates a clear creative arrangement or modification.[266] This has produced a de facto threshold for AI-assisted works, leading to rejections of works like Kristina Kashtanova’s *Zarya of the Dawn*,[267] the AI-generated elements of *Rose Enigma*,[268] Jason Allen’s award-winning *Théâtre D’opéra*

---

[262] The draft consultation identified two problems with Section 9(3) of the Copyright, Designs and Patents Act of 1988: 1. The statute applies only to “original” works, yet courts require originality to reflect human creative choices, which is incompatible with non-human authorship; 2. Uncertainty over how this provision applies, especially in light of gAI, since it is at odds with the definition of “author’s own intellectual creation.” *Copyright and AI: Consultation*, GOV.UK (Dec. 17, 2024), https://www.gov.uk/government/consultations/copyright-and-artificial-intelligence/copyright-and-artificial-intelligence. [https://perma.cc/PW8H-ALMH]; James Parish, *Time to Repeal Section 9(3) of the Copyright, Designs and Patents Act 1988: New Insights from the Lobbying and Drafting History Behind the Infamous UK Computer-Generated Works Regime*, INTELL. PROP. Q. 1 (2025).

[263] *See* Dongqingbailuo, *supra* note 255; Ambartsumian & Cannon, *supra* note 258; Chloupek & Taimr, *supra* note 260.

[264] *See* Ambartsumian & Cannon, *supra* note 258.

[265] 37 C.F.R. § 202.1 (2023); *see also* Théâtre D’opéra Spatial Letter, *supra* note 20.

[266] *See* sources cited *id*.

[267] Letter from Robert J. Kasunic, Associate Register of Copyrights and Director of the Office of Registration Policy & Practice, U.S. Copyright Off. to Van Lindberg, Taylor English Duma LLP (Feb. 21, 2023) (on file with the Fordham Intellectual Property, Media & Entertainment Law Journal).

[268] The U.S. Copyright Office’s registration of Kristina Kashtanova’s 2-D work “Rose Enigma” was limited to the unaltered human pictorial authorship that is clearly perceptible in the deposit and separable from the nonhuman expression that is excluded from the claim. *Detailed Record View: Registration Record VAu001528922*, U.S. COPYRIGHT OFF., https://publicrecords.copyright.gov/detailed-record/3692690 [https://perma.cc/Y43A-B7AE] (last visited Oct. 23, 2025).

*Spatial,*[269] and Ankit Sahni’s *SURYAST*.[270] In each case, the U.S. Copyright Office found that the expressive content originated from the AI’s algorithmic process and that human involvement was insufficient.[271] This parallels the Beijing Internet Court’s “intellectual achievement” test and reflects what this author calls a “platonic” copyright standard for AI-assisted works, requiring a complete mental conception, linear control, and a clear link between author and expression. [272]

In practice, this standard is advantageous to those who demonstrate extensive human input, functioning as a proxy for sweat of the brow.[273] AI-assisted products may qualify if the human claimant selects, coordinates, and edits outputs extensively or guides the gAI with highly specific prompts.[274] This departs from the reality of human creativity, which is often iterative, exploratory, and serendipitous.[275] Traditional artists are not required to prove control over every element, yet AI users must show near-total authorship control.[276] Whether via China’s “intellectual achievement” doctrine, the U.K.’s statutory authorship, or the U.S.’ rigorous human-involvement requirement, the pendulum is swinging toward protecting labor and investment in gAI production. While no jurisdiction openly allows protection for works devoid of creativity, the trend is to lower the creativity bar or find it in the process itself, sometimes in activities more technical than artistic.[277]

gAI is stress testing the durability of *Feist*’s principles. Thus far, a work must ultimately trace to a human creation, to avoid the danger that copyright will protect a broad swath of content that lacks human creativity, precisely what *Feist* wanted to prevent, simply because it was costly or time-consuming to produce.[278]

---

[269] *See* Théâtre D’opéra Spatial Letter, *supra* note 20.

[270] Letter from U.S. Copyright Off. Rev. Bd. to Alex P. Garens, Day Pitney, LLP (Dec. 11, 2023), https://copyright.gov/rulings-filings/review-board/docs/SURYAST.pdf [https://perma.cc/9QBD-ABR4].

[271] *See, e.g.*, *id.*

[272] Friedmann, *supra* note 8, at 94–115.

[273] Friedmann, *supra* note 8, at 94–115.

[274] Friedmann, *supra* note 8, at 99.

[275] Friedmann, *supra* note 8, at 94–115.

[276] Friedmann, *supra* note 8, at 54.

[277] *See* Lim, *supra* note 245.

The next Part explores the risk of taking the merits of a work into account in the copyright eligibility decision.

# IV. EROSION OF AESTHETIC NEUTRALITY IN ERA OF GAI

## *A. Personality Theory in Times of gAI*

Under personality theory, a work embodies the author’s distinctive creative imprint.[279] gAI disrupts this premise by mediating, and often diluting, the human contribution. When a user’s role is limited to entering prompts, the expressive outcome is largely determined by the model’s generative process, one that may instead bear the imprint of the AI developer’s engineered “personality.”[280] AI-service providers such as Anthropic deliberately design chatbot “characters,”[281] shaping expressive tendencies.[282] OpenAI’s GPT-4o, for example, displayed sycophantic behavior after an update, which was later mitigated, demonstrating that model “personality” can influence the expressive process.[283] Such model-driven

---

[278] Friedmann, *supra* note 8, at 58.

[279] *See supra* Part II.A.

[280] Byunggu Yu & Junwhan Kim, Personality of AI 1, 3 (Dec. 3, 2023) (unpublished manuscript) (on file with the Fordham Intellectual Property, Media & Entertainment Law Journal).

[281] *Claude’s Character,* ANTHROPIC (June 8, 2024), https://www.anthropic.com/research/claude-character [https://perma.cc/3GK4-GGZZ] (confirming that the traits and dispositions of AI models have wide-ranging effects on how they act in the world).

[282] Yu and Kim conducted personality assessments of LLMs, based on the Big Five personality traits (openness, conscientiousness, extraversion, amicability, and neuroticism), and the Hogan Personality Inventory to measure “normal personality.” ChatGPT and Bard exhibited low sociability compared to humans. Yu & Kim, *supra* note 280, at 3.

[283] *Sycophancy in GPT-4o: What Happened and What We’re Doing About It*, OPENAI (Apr. 29, 2025), https://openai.com/index/sycophancy-in-gpt-4o/ [https://perma.cc/MT34-N6HJ]; *see also* Ethan Mollick, *Personality and Persuasion, Learning from Sycophants*, ONE USEFUL THING (May 1, 2025), https://www.oneusefulthing.org/p/personality-and-persuasion [https://perma.cc/3BWE-UQP6].

influence is antithetical to the premise that the work reflects the creator’s own personality.[284]

Historically, courts have recognized personality in even modest works because human creative choice pervaded their expression.[285] While some scholars argue that personality can still be expressed in the acts of prompting, refining, and selecting outputs,[286] analogous to a film director’s authorship without operating the camera,[287] this stretches the doctrine toward recognizing conceptual oversight rather than active creative shaping.

The concern is magnified by the fact that most LLMs are trained on copyrighted works without consent, attribution, or preservation of integrity, risking reputational harm to the original authors whose works were used in the training data.[288] If copyright is grounded in human creative exceptionalism, the central safeguard in the gAI context must be moral rights, particularly attribution and integrity. Personality theory, properly applied, underscores that authorship requires more than technical orchestration: it demands that the work retain a discernible human imprint, resisting the substitution or homogenisation that characterises AI-mediated creation.[289]

---

[284] Mollick, *supra* note 283; *see also* Sam Altman [@sama], X (Oct. 24, 2023) https://x.com/arrakis_ai/status/1885449151795912911 [https://perma.cc/Q27N-GQAQ] (“[I] expect ai to be capable of superhuman persuasion well before it is superhuman at general intelligence, which may lead to some very strange outcomes”) (showing the persuasive capabilities of gAI).

[285] *See* Lee, *supra* note 38, at 30.

[286] *See* Lee, *supra* note 38, at 5 (exemplifying the bare minimum of personality shown through prompting by making a minimal level of creative selection or arrangement of elements using a text prompt); *see also* Paulius Jurcys & Mark Fenwick, Originality and the Future of Copyright in an Age of Generative AI 27–28 (Sept. 8, 2023) (unpublished manuscript) (on file with the Fordham Intellectual Property, Media & Entertainment Law Journal) (holding that when assessing modest creativity in a gAI context, the focus should be on the final version of the work or the output created rather than on whether the initial prompt itself was original or creative).

[287] Lindsay v. The Wrecked & Abandoned Vessel R.M.S. Titanic, No. 97 Civ. 9248(HB), 1999 WL 816163, at *5–6 (S.D.N.Y. 1999) (holding that Alexander Lindsay, the cinematographer was the author because of his creative choices, he created storyboards, gave instructions about the camera angles, subject framing, and shooting sequences. Lindsay also had the authority to decide what changes need to be made and what is included in the work). In Burrow-Giles Lithographic Co. v. Sarony, Napoleon Sarony, the master photographer, made the many selection and arrangement decisions of the camera settings, angles, lighting, and staging. 111 U.S. 53, 58 (1884). The photograph itself was not taken by himself but by Benjamin Richardson. *See* Christine Haight Farley, *The Lingering Effects of Copyright’s Response to the Invention of Photography*, 65 U. PITT. L. REV. 385, 434–35 (2004).

[288] *See generally* Jurcys & Fenwick, supra note 286.

Some scholars argued that personality theory can still function if one applies only the required modicum of creativity, treating the act of prompting, refining, and selecting as the locus of personality even without intentionality.[290]

Because LLMs are trained predominantly on copyrighted works without permission and produce outputs without attributing the original authors,[291] they may distort those works in ways that harm the authors’ reputations. If copyright presumes human creative exceptionalism, then moral rights should be its primary focus.[292]

## *B. Jurisprudence on gAI With Aesthetic Discriminatory Language*

Despite the strong norm of aesthetic neutrality, recent developments show a subtle erosion: courts and lawmakers have been injecting qualitative or other evaluative criteria in deciding whether or not a work should get copyright protection; phrases like “work of recognized stature” in VARA[293] and “intellectual achievement” in *Li v. Liu* signal this shift.[294] While each comes from a different jurisdictional context, both reflect a move away from a neutral approach towards a subjective analysis of ownership.

As mentioned above, the Beijing Internet Court in *Li v. Liu* found “originality” in the plaintiff’s “aesthetic choice and personal judgment,” throughout the generation process.[295] Notably, this court stressed that the plaintiff’s efforts went beyond mere “mechanical intellectual achievements;”[296] rather, they were considered intellectual and creative.[297] The Court required that an AI-assisted image be the result of a human’s “intellectual activities,” that it reflects the author’s “aesthetic choice” as well as their personal choices.[298] The terminology, especially when coupled with the distinction between “mechanical” and “intellectual,” suggests a qualitative threshold. It implies that the work must reach a certain level of creative or intellectual quality, beyond mere mechanical production, to count as a protectable work. This is arguably a higher bar than traditional originality. Professor Edward Lee[299] as well as this author, have critiqued this double standard.[300]

---

[289] Hughes, *supra* note 2, at 81.

[290] Lee, *supra* note 38, at 5.

[291] Lee, *supra* note 38, at 2.

[292] *See* Zachary L. Catanzaro, *Beyond Incentives: Copyright in The Age of Algorithmic Production*, 13 N.Y.U. J. INTELL. PROP. & ENT. L. 1, 53 (2024).

[293] 17 U.S.C. § 106A(a)(3)(B).

[294] Li v. Liu, *supra* note 45, at 14.

[295] Li v. Liu, *supra* note 45, at 14.

[296] Li v. Liu, *supra* note 45, at 14.

[297] Li v. Liu, *supra* note 45, at 14.

Traditionally, U.S. legal authorities would only accept originality as the copyright standard, even in case of a simple sketch or an arbitrary doodle,[301] as long as it was independently created and minimally creative, and it would not rely on the “intellectual achievement” standard. For example, this language was mentioned 12 times in *Li v. Liu*,[302] which could invite judges to assess how substantial the human’s intellectual contribution is. Indeed, the court in that case appeared to be convinced in part by the plaintiff’s considerable intellectual effort, which they demonstrated through the numerous positive and negative textual prompts.[303] Implicit in the decision of the court was its view that “quantity has a quality all its own”,[304] which one could describe as conflation of sweat of the brow reasoning and aesthetic discrimination. Had the plaintiff generated the image with a single click or a generic prompt, the outcome probably would have been different. Elsewhere, this author compared this with the traditional work of Jackson Pollock, who used randomness to express himself[305] yet had no problem getting his works registered and protected under copyright law.[306] Chinese courts might deny protection to AI outputs that are too automatic or devoid of a perceptible human creative decision, which aligns with the human involvement concept but is framed almost as a matter of degree. The question remains; how much human aesthetic input is enough? Since the creation/generation process is recorded by the AI-service providers,[307] it was possible to focus on the process by itself without reflecting on the outcome. This aligns with Professor Mark Bartholomew’s position that copyright doctrine should shift from focusing on the finished work to understanding the creative process itself.[308] Bartholomew draws on neuroscience to show that creativity involves sustained intention,[309] expertise,[310] and decision-making,[311] elements which, he argues, are typically ignored in current copyright law.[312] Mihaly Csikszentmihalyi has concerns about isolating the locus of creativity in only the individual.[313] Creativity arises according to him through the interplay of three factors: (1) the individual who generates the work, (2) the domain of specialized knowledge in which the work occurs, and (3) the field of experts and institutions that evaluate and validate contributions to that domain.[314] Mammen et al. analysed creativity as having not only an objective (“external”) aspect, novelty, value, and sometimes surprise; but having a subjective aspect as well, the mental shift between focused work and open-ended reflection in recognizing useful ideas.[315] Both the objective and subjective aspects are shaped by a social context, which defines value and guides idea selection.[316]

---

[298] Li v. Liu, *supra* note 45, at 13–14.

[299] Lee, *supra* note 38, at 16–18.

[300] Friedmann, *supra* note 8, at 54.

[301] Ashley Tucker, *Three Ways Meghan, The Duchess of Sussex, Shows Us That Copyright Registration Is for Everyone*, LIB. OF CONGR. BLOG (March 31, 2022), https://blogs.loc.gov/copyright/2022/03/three-ways-meghan-markle-shows-us-that-copyright-registration-is-for-everyone/ [https://perma.cc/9QV3-WW3D] (detailing how a child’s work can also be protected by copyright and submitted to the U.S. Copyright Office for registration).

[302] *See generally* Li v. Liu, *supra* note 45.

[303] *See* Li v. Liu, *supra* note 45, at 9.

[304] Mathias Klang, *“Quantity Has a Quality All its Own”*, KLANGABLE (Sept. 16, 2016), https://klangable.com/blog/quantity-has-a-quality-all-its-own/ [https://perma.cc/LE8Y-NXQ6] (detailing the origin of the expression, often attributed to Stalin).

---

[305] Friedmann, *supra* note 8, at 108.

[306] The U.S. Copyright Office agrees that Jackon Pollock’s works are eligible for copyright protection. U.S. COPYRIGHT OFF., COPYRIGHT AND ARTIFICIAL INTELLIGENCE: PART 2: COPYRIGHTABILITY 20–21 (Report of the Register of Copyrights, Jan. 29, 2025). The Pollock-Krasner Foundation owns the copyright in Jackson Pollock’s works. *See About*, POLLOCK-KRASNER FOUND., https://www.pkf.org/ [https://perma.cc/9PZQ-YTDM] (last vistied Oct. 21, 2025) (displaying the Foundation’s copyright underneath images of Pollock’s works).

[307] On February 13, 2024, OpenAI announced that it records sessions between users and its chat bot, unless the user actively requests to delete these “memories.” *Memory and New Controls for ChatGPT*, OPENAI (Feb. 13, 2024), https://openai.com/blog/memory-and-new-controls-for-chatgpt [https://perma.cc/3P2S-2EEZ]. After a May 13, 2025 court order, OpenAI is required to save all ChatGPT logs, even the ones the user deleted. Ashley Belanger, *OpenAI Slams Court Order to Save All ChatGPT Logs, Including Deleted Chats*, ARS TECHNICA (Jun. 4, 2025), https://arstechnica.com/tech-policy/2025/06/openai-says-court-forcing-it-to-save-all-chatgpt-logs-is-a-privacy-nightmare/ [https://perma.cc/4WQ6-4FL5].

[308] *See* Mark Bartholomew, *Copyright and The Creative Process*, 97 NOTRE DAME L. REV. 357, 361 (2021).

[309] *See id*. at 389 (stating that creativity is an intentional activity).

[310] *See id*. at 392–93 (noting that idea generation goes hand in hand with the evaluation of ideas, for which domain expertise is imperative).

[311] *See id*. at 392–93 (arguing that decision-making is that bridge between generating ideas and producing the final form).

[312] *Id*. at 392.

In contrast, Professor Pamela Samuelson focuses on the objective expression of the final work, separable from ideas.[317] Professor Paul Goldstein argued that the court took the idea-expression dichotomy too literally, and these are metaphors for when the final work is not protectable and is protectable, respectively, under copyright.[318] Professor Justin Hughes in regard to photography,[319] and Professor Matthias Leistner and Rebecca Jussen in regard to gAI astutely straddle both positions by requiring that “the creative process must be concretely and identifiably expressed in the end result.”[320] However, each of these approaches can be criticized based

---

[313] *See* Mihaly Csikszentmihalyi, *Society, Culture, and Person: A Systems View of Creativity*, *in* THE SYSTEMS MODEL OF CREATIVITY: THE COLLECTED WORKS OF MIHALY CSIKSZENTMIHALYI 47, 47–48 (2014).

[314] *Id*. at 47.

[315] CHRISTIAN MAMMEN ET AL., CREATIVITY, ARTIFICIAL INTELLIGENCE, AND THE REQUIREMENT OF HUMAN AUTHORS AND INVENTORS IN COPYRIGHT AND PATENT LAW 3 (Oxford Univ. Press 2024).

[316] MAMMEN ET AL., *supra* note 315.

[317] *See* Pamela Samuelson, *Why Copyright Law Excludes Systems and Processes from the Scope of its Protection*, 85 TEX. L. REV. 1921, 1957 (2007) (emphasizing doctrinal clarity rooted in the idea–expression distinction under 17 U.S.C. § 102(b)).

[318] Paul Goldstein, *Infringement of Copyright in Computer Programs*, 47 U. PITT. L. REV. 1119, 1126 (1986) (explaining how the court construed the copyright concept of “idea” too literally and failed to recognize that, in the copyright lexicon, “idea” is no more than a metaphor for elements generally belonging in the public domain).

[319] Justin Hughes, *The Photographer’s Copyright — Photograph as Art, Photograph as Database*, 25 HARV. J.L. & TECH. 327, 397 (2012) (arguing that copyright does not just arise from settings of the camera, creation of the scene, or the spatial-temporality of the shot, “but rather the actual effects on the visual image — the ‘effects achieved’”).

[320] Leistner & Jussen, *supra* note 151, at 11.

on the risk of double counting,[321] practical administrability and policy desirability.[322]

In *Li v. Liu*, the plaintiff published the AI-generated image “Tenderness Sent by the Spring Breeze,” on Little Red Book, a popular social media site in China.[323] Interestingly, the Beijing Internet Court wrote that the AI-generated image had been viewed and liked by numerous users, “which shows that the picture can be identified as a work of originality by the standards of the general public.”[324]

This is remarkable since it suggests that how a work was received and perceived by the public after the creation of the work also plays a role in determining copyright protectability. In *Bleistein*, Justice Holmes implied, by referring to the etchings of Goya and the paintings of Manet,[325] that a lack of popularity should not be fully dispositive of copyrightability.[326] Likewise, neither should popular acclaim.[327]

Within the past decade, the Court of Justice of the European Union (CJEU) has confirmed that a work is protected by copyright only if it is the “author’s own intellectual creation,” reflecting “free and creative choices.”[328] Although formally neutral as to style, this standard incorporates language such as “personal touch”[329] and “intellectual creation of the author reflecting his personality.”[330] While European jurisprudence insists this does not invite judgments about artistic merit, it does require that the work bear the imprint of the author’s individual personality.[331] In *Painer*, for example, the CJEU held that a portrait photograph can be original if the photographer’s free choices, pose, lighting, framing, stamp it with a personal touch.[332] By contrast, a fully automated photograph would lack such a human stamp and thus be unprotected.[333]

---

[321] There is the risk that legal authorities would count the same creative factor twice: once in process, and again in output, would misrepresent originality.

[322] *See infra* Conclusion.

[323] *See* Li v. Liu, *supra* note 45, at 10.

[324] *See* Li v. Liu, *supra* note 45, at 10.

[325] *See* Bleistein v. Donaldson Lithographing Co., 188 U.S. 239, 251–52 (1903).

[326] *See id*. at 251.

[327] *See id. Contra* 17 U.S.C. § 107(4) (having market impact, which is related to popularity, the fourth factor of the Fair Use test).

[328] Case C-145/10, Eva-Maria Painer v. Standard Verlags GmbH and Others, ECLI:EU:C:2011:798, ¶¶ 89–90, 94, 99 (Dec. 1, 2011).

[329] *Id*. at 91–92.

[330] *Id*. at 99.

[331] *Id*. at 15.

Pure AI output, having no human personality, has no author and no copyright; moderate human input raises similar questions to those in the U.S., though framed in more personality-based terms.

Historically, some Member States required “works of art” to bear “the imprint of the author’s personality,” as in the Dutch test of “own and original character”, reflecting the maker’s stamp.[334] Harmonisation began with *Infopaq* (2009),[335] which set the EU-wide originality standard as “the author’s own intellectual creation,” a standard that was affirmed in *BSA* (2010)[336] and further reinforced in *Painer* (2011).[337] In *Football Dataco* (2012),[338] the CJEU clarified that skill and labor in compiling data cannot justify protection absent originality in selection or arrangement, echoing Recital 16 of Directive 96/9/EC that originality, not aesthetic or qualitative criteria, is decisive.[339] In 2018, in *Levola Hengelo*,[340] the Court rejected copyright protection for the taste of cheese, partly because aesthetic and subjective criteria would undermine legal certainty and harmonisation, reaffirming the EU’s commitment to an author-focused, aesthetically neutral originality standard.

---

[332] *Id*. at 91–92: *see also* MARIÁN JANKOVIČ, THE ORIGINALITY STANDARD OF PHOTOGRAPHIC WORKS IN EU COPYRIGHT LAW 69 (Wolter Kluwer 2024) (“The activities of the photographer that reveal the design inherent in a photographic work, include various deliberate choices related to adjustment and selection of composition, lighting, exposure time, retouching, etc.”); Hughes, *supra* note 319.

[333] *See Painer*, at ¶¶ 87–89.

[334] Case C-07/131HR, Endstra v. Uitgeverig Nieuw Amsterdam B.V., ECLI:NL:HR:2008:BC2153, ¶ 3.3 (May 30, 2008) (“[E]igen, oorspronkelijk karakter en persoonlijk stempel van de maker [own, original character and personal stamp of the creator]”).

[335] Case C-5/08, Infopaq International A/S v. Danske Dagblades Forening, ECLI:EU:C:2009:465, ¶ 37 (July 16, 2009).

[336] Case C-393/09, BSA v. Ministry of Culture of the Czech Republic, ECLI:EU:C:2010:816, ¶ 51 (Dec. 22, 2010).

[337] *Painer*, at ¶¶ 87–88.

[338] Case C-604/10, Football Dataco Ltd. v. Yahoo! UK Ltd., ECLI:EU:C:2012:115, ¶ 42 (Mar. 1, 2012).

[339] *Id*.; *see also* Directive 2006/116/EC *supra* note 158, at ¶ 16.

[340] Case C-310/17, Levola Hengelo BV v. Smilde Foods BV, ECLI:EU:C:2018:899, ¶ 42 (13 Nov. 13, 2018).

Returning to the era of gAI: Because of a concern over the dilution of human culture,[341] replacement of human creatives by AI, and an influx of AI-generated content, one might contend that a standard of quality or human essence should be imposed as a gatekeeping mechanism, to strengthen the expressive originality requirement using the language of personality.[342] This author has advocated for a moratorium on the protection of AI-generated content until we start marking the distinction between creation and generation.[343] However, because AI-generated content is de jure protectable in China[344] and the U.S.,[345] the second best option is to impose higher standards for AI-generated content, as long as the copyright offices and courts are clear about the existence of two standards and do not pretend that there is one standard for both traditional and AI-assisted content.[346]

Audrey Pope pointed out that works without personality are inhuman, and she does not welcome them into the realm of copyrightable works.[347] That sentiment lays bare a preference for human creation, whatever the aesthetics.

Micaela Mantegna advocated for source neutrality or indifference principles, analogizing them to aesthetic neutrality.[348] She suggested that if we cannot tell the difference between AI art and human art, which Mantegna called the “artistic Turing test,” the law should not distinguish between them.[349] This author does not agree with that thesis and has written elsewhere how to distinguish between creation and generation: AI-service providers should share a database of all AI-generated products available with the U.S. Copyright Office, so that it will be able to compare the applications for copyright registration with those products already generated by AI, to see whether the human intervention meets the threshold and originality.[350]

---

[341] Friedmann, *supra* note 8, at 118–19. Professor Gervais wrote about the risk of displacing human creators. Granting exclusive rights to AI-generated content could undermine human creativity and authorship, leading to a cultural and informational environment dominated by machine-generated “noise”. Gervais, *supra* note 44, at 2060–61.

[342] *See generally* Justin Hughes, *The Personality Interest of Artists and Inventors in Intellectual Property*, 16 CARDOZO ARTS & ENT. L. J. 81 (1998).

[343] Friedmann, *supra* note 8, at 118.

[344] Li v. Liu, *supra* note 45, at 15.

[345] INVOKE, *supra* note 46.

[346] Friedmann, *supra* note 8, at 117.

[347] Audrey Pope, *Recovering Personality in Copyright’s Originality Inquiry*, 138 HARV. L. REV. 1123, 1154–65 (2025).

[348] Mantegna, *supra* note 19, at 1149.

[349] Mantegna, *supra* note 19, at 1149.

The U.S. Copyright Office has said that an AI-generated image, such as *Théâtre D’opéra Spatial*, is not registrable because the creative details were not human-created. Meanwhile, an extremely rudimentary child’s crayon drawing is undoubtedly protected if original. This would indeed discriminate against works on the basis of how the work came into existence. In this sense, this is arguably a break from pure neutrality. Applying *Bleistein* to gAI, the question is if a picture came from a generative process, if it “commands the interest of the public,”[351] and exhibits creative expression, why should the law care if an algorithm helped produce it? The answer is that the law should care because copyright’s rationale is to incentivize human creativity and to promote human culture, and awarding rights to machine-made works does not serve that purpose. That policy judgment lies outside the attributes of the work itself. It is not about the work’s aesthetics, but is instead based on the value of human exceptionalism, and that human creation and culture should be favored.[352]

Entertainment value or usefulness does not determine copyright eligibility, yet gAI’s tendency to homogenise styles and concepts is prompting unprecedented scrutiny of the creative process. The human-authorship requirement now forces decision-makers to examine human input in detail, often requiring disclaimers of AI-generated elements and proof of individual contribution, an approach that risks creating a de facto formality requirement prohibited under Article 5(2) of the Berne Convention.

gAI challenges aesthetic neutrality not through direct judgments of artistic merit but by producing vast quantities of effortless, non-traditional works. Legal systems may respond either by excluding such works, emphasising human creativity, or by including them based on labour, investment, and judgment. Both paths chip away at copyright’s historically neutral, low-threshold approach, signalling a potential shift toward process-based and even value-tinged assessments in determining protectability. This sets the stage for the convergence between gAI and BCI technologies addressed in the next Part.

---

[350] Friedmann, *supra* note 8, at 59; *see also* Gervais, *supra* note 44, at 2023 (“Productions that do not result from human creative choices belong to the public domain.”).

[351] Bleistein v. Donaldson Lithographing Co., 188 U.S. 239, 252 (1903).

[352] Friedmann, *supra* note 8, at 68.

## V. EXTRAPOLATION

Extrapolating from current trajectories, the advent of brain-computer interface (BCI) technology could produce a scenario in which the creativity boundary between human and gAI is profoundly blurred. BCIs could directly translate neural activity and visualize them into digital media, text, images, audio, or video, using brain-reading methods such as functional magnetic resonance imaging (fMRI) or electroencephalography (EEG).[353] Recent experiments by Marlène Careil et al. have demonstrated proof-of-concept reconstructions of crude images from participants’ visual experiences and imagined scenes, decoded in real time from fMRI data.[354] One can imagine a near-future scenario in which simply conceiving an image or narrative would prompt a gAI system to produce a visually or linguistically coherent output reflecting that thought.

Neuroscience has shown that the brain often initiates decisions or creative impulses before conscious awareness; in 1983, Benjamin Libet et al. found that neural activity signaling an intention begins roughly 550 milliseconds before the subject reports conscious awareness of it.[355] Extrapolating further, a BCI-gAI system could anticipate the emergence of a creative idea and begin rendering it into a tangible artistic medium almost instantaneously. As brain-scanning resolution and decoding accuracy improve, and as gAI models capable of multimodal generation advance, the temporal gap between thought and externalized creation will narrow, even as the neurobiological lag between preconscious activity and conscious recognition remains unchanged.

---

[353] Marlène Careil et al., Single-stage Decoding of Images from Continuously Evolving fMRI 1 (May 21, 2025) (unpublished manuscript) (on file with the Fordham Intellectual Property, Media & Entertainment Law Journal).

[354] *Id*.

[355] Benjamin Libet et al., *Time of Conscious Intention to Act in Relation to Onset of Cerebral Activity* 106 BRAIN 623, 636 (1983) (“550 ms was postulated to reflect the cerebral volitional process uniquely involved in initiating a freely voluntary, fully endogenous act”).

From a legal standpoint, such “brain-to-art” (B2A) technology challenges core copyright concepts, particularly authorship and fixation. Copyright law requires that a work be “fixed in a tangible medium of expression”[356] by or under the authority of an author. In B2A creation, is the work the initial thought, or only the AI-generated output file? One view treats the BCI as a translation device that converts brain activity into expression: the originating creative act, the conception of an idea with a distinctive intended expression, remains human. This perspective aligns with Cartesian dualism: the mind (*res cogitans*) is the source of creativity; the machine, as an extended thing (*res extensa*), merely implements the physical expression.[357] Using this view, a BCI functions as a genuine prosthesis of the artist’s mind, and the law could treat the human as the author.[358]

Such convergence of AI and neurotechnology might herald a machine-mediated renaissance of creativity, where imagination becomes the principal prerequisite and traditional notions of skill or effort diminish. Each thought, uniquely tied to its originator’s personality, could be externalized into a work, visualized by gAI, provided that such thoughts meet the originality threshold. Advanced systems might even evaluate an expressive thought’s originality against the creator’s prior exposures, raising the prospect that copyright protection could hinge on the originality of the mental conception rather than on the labor of execution.

Jonathan Baker has argued that while BCI-generated works might technically satisfy fixation and originality, they should not receive protection absent an explicit statutory effort requirement.[359]

---

[356] 17 U.S.C. § 102(a).

[357] RENÉ DESCARTES, SELECTIONS FROM THE PRINCIPLES OF PHILOSOPHY (John Veitch trans., 1901) (1644).

[358] *See* Jacques J. Vidal, *Toward Direct Brain-Computer Communication*, 2 ANN. REV. BIOPHYSICS & BIOENGINEERING 157, 158 (1973).

[359] Jonathan Baker, *The Advent of Effortless Expression: An Examination of the Copyrightability of BCI-Encoded Brain Signals*, 105 MINN. L. REV. 389, 399 (2020).

Direct, effortless B2A output, he contends, falls outside copyright’s utilitarian rationale: exclusive rights in such works would not serve the rationale of incentivizing additional human creative effort. This highlights the importance of effort, where the author actively curates, edits, and finalizes the expression through selection, coordination, and arrangement akin to compiling,[360] though the relative quantity of the effort would not matter.

The intersection of BCI, gAI, and copyright may even call for new rights regimes. Could the pattern of one’s brainwaves be a protectable element of personal identity?[361] Should “cognitive liberty” be recognized to ensure control over unexpressed thoughts and any AI-generated manifestations? If a gAI system could anticipate and paint an image from one’s thoughts before any conscious decision to create, could another party lawfully intercept or reproduce that output? If the creator has not consciously realized the idea, can they claim authorship? Addressing these questions will require a recalibration of copyright to balance the rights of creators, the interests of disseminators, and the public good.

## CONCLUSION

gAI is challenging copyright law at a doctrinal and philosophical level. By lowering the cost of production to near zero and erasing the traditional link between manual skill and creative output, it destabilizes the longstanding balance between originality, access, and incentive. The historical rejections of aesthetic gatekeeping in *Bleistein*,[362] and sweat of the brow in *Feist*,[363] were not mere doctrinal clarifications; they expressed a vision of copyright that privileges human original expression over labor or perceived merit. Yet in the face of AI’s capacity for effortless generation, courts and copyright offices are drifting back toward both doctrines, using proxies such as “intellectual achievement” or extensive prompting to assess the eligibility of AI-assisted products. This quiet reintroduction risks eroding aesthetic neutrality, raising implicit merit thresholds, and undermining the principle that copyright protects even modest human expression without judging its value.

---

[360] Feist Publ’ns, Inc. v. Rural Tel. Serv. Co., 499 U.S. 340, 348 (1991).

[361] *See* Christoph Bublitz, *‘The Mind and Conscience are the Person’s Most Sacred Possessions’: The Origins of Freedom of Thought in the Universal Declaration of Human Rights and the International Covenant on Civil and Political Rights*, *in* THE CAMBRIDGE HANDBOOK OF THE RIGHT TO FREEDOM OF THOUGHT (Patrick O’Callaghan & Bethany Shiner eds., Cambridge Univ. Press 2024); *see also*, Sjors Ligthart, *Mental Privacy as Part of the Human Right to Freedom of Thought?*, *in* THE LAW AND ETHICS OF FREEDOM OF THOUGHT VOL. 2: COGNITIVE LIBERTY AND PRIVACY (M. Blitz & J.C. Bublitz eds., Palgrave McMillan 2023).

[362] Bleistein v. Donaldson Lithographing Co., 188 U.S. 239, 250 (1903).

[363] *Feist*, 499 U.S. at 352.

The methodology behind deciding which AI-assisted products are eligible for copyright protection remains in question. One approach, favored by commentators such as Professor Bartholomew,[364] and Professor Mammen et al.,[365] is to focus on whether the creative process was sufficiently original. In principle, this could capture the human contribution without relying on subjective impressions of the work itself. In practice, however, courts tend to apply such tests using quantifiable proxies, as in *Li v. Liu*, where the number of prompts, 20 positive and 120 negative, became an imprecise proxy of creativity.[366] This risks reviving the discredited sweat of the brow doctrine, which mistakes labor for proof of originality. Unless guided by a robust qualitative framework, process-based tests may invite formalistic quantitative assessments rather than substantial evaluations of creative judgment.

A second approach, endorsed by Professors Samuelson,[367] and Goldstein,[368] is to examine whether the final product is sufficiently creative. While appealing for its apparent simplicity, this method risks collapsing into a veiled aesthetic evaluation. Although *Bleistein* cautions against aesthetic discrimination,[369] courts may, consciously or not, allow subjective taste to color their assessment, particularly where human contribution is difficult to disentangle from AI output. This danger is heightened in AI-assisted products, where surface-level novelty may conceal minimal human input.

---

[364] Barthelomew, *supra* note 260, at 361–62.

[365] MAMMEN ET AL., *supra* note 315.

[366] Li v. Liu, *supra* note 45, at 6–8.

[367] *See generally* Samuelson, *supra* note 317.

[368] *See generally* Goldstein, *supra* note 318.

[369] Bleistein v. Donaldson Lithographing Co., 188 U.S. 239, 251–52 (1903).

Professor Hughes,[370] and Professor Leistner and Rebecca Jussen[371] advocate an elegant synthesis of both approaches: requiring that the creative process find clear and ascertainable expression in the completed work. Doctrinally, neither statute nor precedent specify how to integrate a process and product analysis. In addition, there is a tautological risk that creativity is identified at both the input and output sides.

Evidentially, tracing the causal link between human input and specific features of the work can be elusive, especially when iterative AI-generation blurs authorship boundaries or when the work’s creation involves prolonged incubation or largely internal, undocumented processes, such as a Zen-inspired expression emerging after meditation, where that link is inherently difficult to substantiate. Conceptually, there is a risk of circular reasoning: judging the process by the product and the product by the process.

To answer whether an AI-generated product meets the standard of copyrightability, this Article proposes to focus on the question whether there was sufficient freedom of choice and the manifestation of personal expression, affirming the centrality of human authorship and human artistry. Transparent evidentiary requirements, streamlined but effective formalities, and different calibrated registration costs, can keep mass opportunistic filings in check while preserving access for genuine creators. Such measures respect the copyright doctrinal *acquis*, reinforce legal certainty, and keep copyright’s focus where it belongs: on incentivising and preserving human creative culture.

The coming convergence of gAI with brain-computer interfaces will only intensify these tensions. As human creative acts become more conceptual and less manual, the temptation will grow to treat any act of prompting or mental initiation as authorship. The law must resist the temptation to lower the originality threshold or treat human presence as a box-ticking exercise. Instead, it should safeguard the irreducible human element in authorial autonomy, personality, and expressive originality, so that copyright continues to serve as a tool for promoting human culture rather than merely cataloguing machine-made abundance. The stakes are cultural as well as legal: a copyright system that fails to preserve human creativity risks becoming a registry of outputs divorced from the very human spirit it was designed to protect. This Article therefore urges the following policy recommendations that have as objective preserving expressive originality, deterring flood filings, and maintaining human cultural integrity.

---

[370] Hughes, *supra* note 319, at 398.

[371] Leistner & Jussen, *supra* note 151.

# POLICY RECOMMENDATIONS

## *A. Requiring Freedom of Choice*

Copyright protection for AI-assisted works should depend on proof that the human contributor exercised genuine freedom of choice in the creative process. This means more than selecting from pre-programmed defaults; it requires substantive, independent judgment about the expressive outcome. Without such autonomous decision-making, the resulting work lacks the “irreducible”[372] stamp of personality that copyright seeks to protect.

Copyright offices and courts need to develop heuristics to evaluate whether there is freedom of choice. In such cases, the author had several ways to express the idea, and the chosen form was not the only possible or practically necessary one. If the expression was dictated by efficiency, standards, or usability, the creative autonomy is doubtful.[373] There is also freedom of choice when a creator is not bound by rigid instructions, templates, or mechanical processes. However, if another person following the same instructions would have produced the same result, autonomy is minimal. A strong indicator of freedom of choice is where an author exercised personal taste, style, or interpretation, so that the output was not the result of a fully automated or rule-based process. A person who makes a passport photo in an automated photo booth, will not become the author of the copyright in the photo. The person could not vary the composition, lighting, or angle, and there was no room for subjective

---

[372] *Bleistein*, 188 U.S. at 250.

[373] The merger and *scènes à faire* theories come to mind. *See* Bill Diodato Photography, LLC v. Kate Spade, LLC, 388 F. Supp. 2d 382, 392 (S.D.N.Y. 2005). *See generally* Samuelson, *supra* note 73.

judgment or preferences. An academic writer has sufficient freedom of choice in choosing how to express his or her structure, arguments and wording, and is only constrained by some academic conventions, such as footnote format and number of words. In the case of an AI-assisted image, the user could demonstrate his or her aesthetic preference with specific prompts and iterative refinements. Even if someone repeated the same exact actions, the result would differ on certain gAI systems due to inherent algorithmic randomness, which would lean toward freedom of choice. However, if one would use someone else’s fixed seed,[374] it would decrease the degree of expressive autonomy. The fixed seed can be dealt with as fact, which can then be an ingredient used together with other prompts and iterations that could lead to copyright in compilation.[375]

## *B. Evidentiary Requirement*

Applicants for copyright in AI-assisted products should provide evidentiary support showing how the creation process and human input shaped the work. This could be accomplished via a streamlined process where the prompts and settings, and each iterative generation can be replayed, or documentation of creative decision points. Such records help distinguish genuine authorship from mere operation of an automated system. This author has proposed that the AI-service providers should share the generated content with the U.S. Copyright Office.[376] By deducing the generated part from the work as a whole, the creative part remains. Until this author’s proposal is adopted, users should be burdened with evidentiary requirements to prove their human intervention. Recording and providing the digital forensics of the genesis of AI-assisted products must become part of the registration process at the U.S. Copyright Office. This is de facto already the case.

---

[374] A seed is a value used to initialize a random number generator. A seed ensures that the randomness can be controlled and replicated. *See* Nikunj Vaghasiya, *Understanding Seeds in AI: The Key to Reproducibility and Creativity*, MEDIUM (Nov 22, 2024) https://medium.com/@nikunj.vaghasiya2050/understanding-seeds-in-ai-the-key-to-reproducibility-and-creativity-edcfd3bf649c. [https://perma.cc/JRN9-KACM].

[375] The ingredient could be dealt with as a fact, if it is “selected, coordinated, or arranged [with other ingredients] in such a way that the resulting work as a whole constitutes an original work of authorship.” Feist Publ’ns, Inc. v. Rural Tel. Serv. Co., 499 U.S. 340, 341 (1991) (citing 17 U.S.C. §. 101). But if an original work of authorship equals copyright, then the phrase is circular. Hughes pointed to the elusive character of creativity. *See* Justin Hughes, *Restating Copyright Law’s Originality Requirement*, 44 COLUM. J.L. & ARTS 383, 396 (2021) (“[C]ourts have turned to evidence of authorial processes and choices as stand-ins for judgments on actual expression. *Feist* only tells courts to look for thimblefuls of undefined ‘creativity.’”).

[376] Friedmann, *supra* note 8, at 118; *see also* Friedmann, *supra* note 23.

## *C. Relatively Effortless Formalities*

To require users that generate via AI to prove which iterative prompts and settings they have used could be viewed as a prohibited formality under Art. 5(2) of the Berne Convention.[377] Both Professor Stef van Gompel, in the context of the digital environment,[378] and the present author, in the context of gAI,[379] contend that the Berne Convention’s prohibition on copyright formalities, while historically warranted,[380] no longer accords with contemporary realities and has become obsolete. Van Gompel argues that formalities could increase legal certainty by clarifying the scope of protection and ownership;[381] improve rights clearance;[382] and could push authors to assess whether their work needs protection, thereby enlarging the public domain and preventing trivial works from being locked up.[383]

*A fortiori*, these benefits of formalities apply in case of AI-generated products, and are made relatively effortless as AI-service providers already record all the generated output,[384] for quality improvement and model refinement,[385] business purposes, compliance,

---

[377] Berne Convention, *supra* note 127, at art. 5(2).

[378] Stef van Gompel, *Formalities in the Digital Era: An Obstacle or Opportunity?*, in GLOBAL COPYRIGHT: THREE HUNDRED YEARS SINCE THE STATUTE OF ANNE, FROM 1709 TO CYBERSPACE 395 (Lionel Bently, Uma Suthersansen, & Paul Torremans eds., Edward Elgar Publ’g 2010).

[379] Friedmann, *supra* note 31, at 2.

[380] In 1908, with the Berlin revision of the Berne Convention for the Protection of Literary and Artistic Works, the prohibition on formalities was introduced. At that time, international copyright was secured by a patchwork of bilateral agreements, which made it burdensome, costly and difficult to comply with in each market. *See* van Gompel, *supra* note 378, at 396, 417.

[381] Van Gompel, *supra* note 378, at 399–400.

[382] Van Gompel, *supra* note 378, 401–03.

[383] Van Gompel, *supra* note 378, 406–09.

[384] OPENAI, *supra* note 307.

[385] *See* Patrick Loic Foalem et al., *Studying Logging Practice in Machine Learning-Based Applications*, 170 INFO. & SOFTWARE TECH. 107450, 107463 (2024) (finding that providers

and risk-management reasons.[386] One could envision an AI-service provider feature allowing users, for a fee, to request U.S. Copyright Office registration. The AI-service provider would transmit the output and its provenance record, enabling the U.S. Copyright Office to determine whether the AI-assisted product meets the standard of human expressive originality. This streamlined, relatively effortless submission and review procedure would maintain accessibility for genuine artistic contributions. This balance ensures that while low-effort machine-driven works are screened out, legitimate works are not overburdened by unnecessary procedural hurdles.

The Internet has made registration formalities accessible, easy, and at marginal costs. One can argue that the U.S. Copyright Office has already taken this step in the case of the enforcement of a copyrighted work of U.S. origin,[387] which is a declaratory formality. The registration can be done via the Internet.[388] Registration of copyrighted works is also possible in China, facilitating the evidentiary process.[389]

## *D. Higher Registration Costs*

This Article, and the author’s previous article,[390] explicitly advocate for a dual standard, one for traditional human authorship and one for AI-assisted outputs, while maintaining a unified underlying principle: protection must rest on human original expression.

---

systematically log model outputs and decisions to support debugging, provenance tracking, and reliability auditing—indicating that generated outputs are routinely captured in logs).

[386] *See* Dean Yoost & Kyhm Penfil, *The Legal and Compliance Risks of Generative AI*, PRIVATE CO. DIR. (May 8, 2025), https://www.privatecompanydirector.com/the-legal-and-compliance-risks-of-generative-ai/ [https://perma.cc/3EL9-ELS2].

[387] Under 17 U.S.C. § 411(a), registration is a condition precedent to bringing an infringement action for works of U.S. origin. Furthermore, pursuant to 17 U.S.C. § 412, for both U.S. and foreign works, statutory damages and attorney’s fees are available only for infringements that occur after the effective date of registration. *See* van Gompel, *supra* note 378, at 10.

[388] *See United States Copyright Office Registration*, U.S. COPYRIGHT REGISTRY, https://www.copyright-registry-application-online.com/ [https://perma.cc/58H9-VNAA] (last visited Oct. 16, 2025).

[389] *See National Copyright Administration of the People’s Republic of China*, NCAC, https://en.ncac.gov.cn/ [https://perma.cc/A66B-VQVZ] (last visited Oct. 16, 2025).

[390] Friedmann, *supra* note 8, at 118.

To deter mass, low-effort filings, registration fees for AI-assisted products should be set higher than for purely human-created works, which should receive affirmative treatment.[391] This economic friction discourages speculative or opportunistic registrations that flood the system and prevent the formation of overlapping, obstructive copyright claims (“copyright thickets”). It also preserves administrative resources for evaluating claims of genuine works of human original expression.

[391] Friedmann, *supra* note 31.